\documentclass[11pt,round]{article}
\usepackage{setspace}
\usepackage[top=2cm,bottom=2cm, left=2cm, right=2cm]{geometry}
\usepackage{natbib}
\usepackage{bm}
\usepackage{graphicx}
\usepackage{natbib}
\usepackage{booktabs}
\usepackage{amsfonts}
\usepackage{amsmath,amssymb,amsthm}
\usepackage{algorithm}
\usepackage{algpseudocode}

\usepackage{amsmath,amssymb,amsthm,bm}
\usepackage{algorithm,algpseudocode,float}
\usepackage{subcaption}
\usepackage{caption}
\usepackage[colorlinks=true,linkcolor=blue,citecolor=blue,urlcolor=blue]{hyperref}
\usepackage{tabularx}

\newtheorem{theorem}{Theorem}
\newtheorem{lemma}{Lemma}
\theoremstyle{definition}
\newtheorem{definition}{Definition}
\newtheorem{assumption}{Assumption}
\theoremstyle{remark}
\newtheorem{remark}{Remark}

\newcommand{\R}{\mathbb{R}}
\newcommand{\Sp}{\mathbb{S}^2}
\newcommand{\T}{^{\top}}
\newcommand{\dto}{\xrightarrow{\ d\ }}
\newcommand{\pto}{\xrightarrow{\ p\ }}
\newcommand{\cE}{\bm{\mathcal{E}}}
\newcommand{\cK}{\bm{\mathcal{K}}}
\newcommand{\cR}{\bm{\mathcal{R}}}
\newcommand{\cP}{\mathcal{P}}
\DeclareMathOperator{\diag}{diag}
\DeclareMathOperator{\tr}{tr}
\DeclareMathOperator{\KL}{KL}
\DeclareMathOperator{\ESAG}{ESAG}

\title{A more powerful test for equality of two directional mean vectors using the elliptically symmetric angular Gaussian distribution}
\author{
Michail Tsagris$^1$ and Dimitrios Bagkavos$^2$ \\
\\
$^1$ Department of Economics \& Institute of Research in Education and Digital Social Sciences and \\ Humanities, University of Crete, Gallos Campus, Rethimno, Greece \\
\href{mailto:mtsagris@uoc.gr}{mtsagris@uoc.gr} \\
$^2$ Department of Mathematics, University of Ioannina, Ioannina, Greece \\
\href{mailto:d.bagkavos@uoi.gr}{d.bagkavos@uoi.gr}
}

\begin{document}
\maketitle

\begin{center}
{\bf Abstract}
\end{center}
Spherical data are a special case of directional data that lie on a sphere. In this paper we propose a log--likelihood ratio test for the equality of two mean directions assuming the elliptically symmetric angular Gaussian distribution. The test is shown to be size correct while being substantially more powerful than competing tests when the spherical data exhibit elliptical symmetry. \\
\\
\textbf{Keywords}: spherical data, elliptical symmetry, hypothesis testing

\section{Introduction}
Directional data refer to multivariate observations constrained to have unit norm, defined on the sample space $\mathbb{S}^{d} = \left\lbrace \bm{y} \in \mathbb{R}^{d+1} \,\big\vert\, \left|\left|\bm{y}\right|\right| = 1 \right\rbrace$, where $\left|\left| \cdot \right|\right|$ denotes the Euclidean norm. Directional data arise in a wide range of fields, including geology \citep{racolte2022spherical}, environmental sciences \citep{chen2013new,berghuijs2025streamflow}, image analysis \citep{straub2015,zhe2019directional}, robotics \citep{bullock2014,senanayake2018directional} and medicine \citep{di2022,geraci2023joint}.

Historically, numerous spherical and hyperspherical distributions have been developed, with the von Mises--Fisher (vMF) distribution \citep{fisher1953} and the projected normal distribution \citep{kendall1974} among the earliest and most commonly used. More recent contributions include the spherical Cauchy distribution \citep{kato2020} and the Poisson kernel--based distribution \citep{golzy2020}. Although these distributions assume rotational symmetry, which may limit their applicability in certain contexts, they have demonstrated effectiveness in various scenarios, particularly for spherical data \citep{ tsagris2024}. On the antipode, the literature is rather short though in elliptically symmetric distributions \citep{kent1982,paine2018, tsagris2025,scealy2019}.

Numerous tests have been developed for the case of hypothesis testing of mean directions based on the vMF distribution \citep{watson1956,watson1983a,watson1983b,harrison1986,harrison1988,anderson1995}. However, most of these proposed tests provide no theoretical information as to the asymptotic distribution of their test statistics, with the exception of \cite{rumcheva2017} and \cite{watson1983a,watson1983b}. \cite{tsagris2024} performed a comparison of these tests using extensive simulation studies and concluded that the bootstrap calibrated high concentration $F$--test \citet[pg.~223]{mardia2000}, the log--likelihood ratio test \citet[pg.~224-225]{mardia2000}, the heteroscedastic test of \cite{watson1983a}, and the high concentration log--likelihood ratio test of \cite{rumcheva2017} performed equally well, even when the data were generated from the Kent (that is elliptically symmetric) distribution \citep{kent1982}. More recently, \cite{heslop2023} proposed a bootstrap--based common mean direction test.

In this paper we propose a log--likelihood ratio test assuming the elliptically symmetric angular Gaussian distribution (ESAG) \citep{paine2018}, that requires no bootstrap calibration. Comparing the mean vectors of the ESAG distribution imposes the constraint that the concentration parameters are also equal. We bypass this issue by re--parameterizing the density, disentangling the mean direction from the concentration. Extensive simulation studies showcase that it is size correct, and its power is higher than most of the available tests, even with moderate sample sizes.

The next section briefly presents the ESAG distribution, followed by the re--parameterization and the resulting the log--likelihood ratio test. Section \ref{sec:power} derives the asymptotic power of the test. Section \ref{sims} performs simulation studies comparing the proposed test to existing alternatives showcasing its superiority, while Section \ref{earthquakes} implements it using real data from earthquake locations in the Balkan region. Finally the last section concludes the paper, while Appendix \ref{app:lemma} contains an auxiliary lemma and its proof.

\section{The ESAG distribution}
The density of the elliptically symmetric angular Gaussian (ESAG) distribution (Paine et al., 2018), with mean vector $\bm{m} \in \R^3$ and $3\times 3$ covariance matrix $\bm{V}$, is
\begin{equation} \label{eq:esag}
f(\bm{y};\bm{m},\bm{V}) = \frac{1}{2\pi\left(\bm{y}^\top\bm{V}^{-1}\bm{y}\right)^{3/2}}
\exp\left\{\frac{1}{2}\left[\frac{\left(\bm{y}^\top\bm{m}\right)^2}{\bm{y}^\top\bm{V}^{-1}\bm{y}}-\bm{m}^\top\bm{m}\right]\right\}
M_2\left\{\frac{\bm{y}^\top\bm{m}}{\left(\bm{y}^\top\bm{V}^{-1}\bm{y}\right)^{1/2}}\right\},
\end{equation}
subject to the constraints $\bm{V}\bm{m}=\bm{m}$ and $|\bm{V}|=1$, where
\begin{equation*}
M_2(\alpha)=\int_0^\infty r^2\phi(r-\alpha)\,dr=\left(1+\alpha^2\right)\Phi(\alpha)+\alpha\,\phi(\alpha),
\end{equation*}
and $\phi(\cdot)$ and $\Phi(\cdot)$ denote the standard normal density and distribution functions, respectively.

\subsection{Parametrization of the mean vector}
We write $\bm{m}=k\bm{\mu}$, where $k=\|\bm{m}\|>0$ is the concentration parameter and $\bm{\mu}\in\Sp$ is the mean direction, expressed in spherical coordinates as
\begin{equation} \label{eq:mu}
\bm{\mu}=\left(\cos\theta,\ \sin\theta\cos\varphi,\ \sin\theta\sin\varphi\right)^\top.
\end{equation}

\subsection{Parametrization of the covariance matrix}\label{sec:cov}
The vectors
\begin{equation*}
\bm{\xi}_1=\begin{pmatrix}-\sin\theta\\ \cos\theta\cos\varphi\\ \cos\theta\sin\varphi\end{pmatrix}
\quad\text{and}\quad
\bm{\xi}_2=\begin{pmatrix}0\\ -\sin\varphi\\ \cos\varphi\end{pmatrix}
\end{equation*}
are such that $\{\bm{\mu},\bm{\xi}_1,\bm{\xi}_2\}$ is an orthonormal basis of $\R^3$. With $\bm{\gamma}=(\gamma_1,\gamma_2)^\top\in\R^2$,
\begin{equation} \label{eq:vinv}
\bm{V}^{-1}=\bm{I}_3+\gamma_1\left(\bm{\xi}_1\bm{\xi}_1^\top-\bm{\xi}_2\bm{\xi}_2^\top\right)
+\gamma_2\left(\bm{\xi}_1\bm{\xi}_2^\top+\bm{\xi}_2\bm{\xi}_1^\top\right)
+\eta\left(\bm{\xi}_1\bm{\xi}_1^\top+\bm{\xi}_2\bm{\xi}_2^\top\right),
\end{equation}
where $\eta=\sqrt{\gamma_1^2+\gamma_2^2+1}-1$. Both constraints hold for every $\bm{\gamma}$. Since $\bm{\xi}_1^\top\bm{\mu}=\bm{\xi}_2^\top\bm{\mu}=0$, we have $\bm{V}^{-1}\bm{\mu}=\bm{\mu}$, while, on the tangent plane,
\begin{equation*}
|\bm{V}^{-1}|=\begin{vmatrix}1+\eta+\gamma_1 & \gamma_2\\ \gamma_2 & 1+\eta-\gamma_1\end{vmatrix}
=(1+\eta)^2-\gamma_1^2-\gamma_2^2=1.
\end{equation*}

\subsection{Shape and orientation parameters}\label{sec:shape}
The eigenvalues of $\bm{V}$ are $\rho$, $1$ and $1/\rho$, with $0<\rho\leq 1$, and $\bm{\gamma}$ is linked to $(\rho,\psi)$ via
\begin{equation*}
\gamma_1=\frac{1}{2}\left(\frac{1}{\rho}-\rho\right)\cos 2\psi, \qquad
\gamma_2=\frac{1}{2}\left(\frac{1}{\rho}-\rho\right)\sin 2\psi.
\end{equation*}
From $\|\bm{\gamma}\|=(\rho^{-1}-\rho)/2$ and $1+\eta=(\rho^{-1}+\rho)/2$, the inverse transformation is
\begin{equation} \label{eq:rhopsi}
\rho=1+\eta-\|\bm{\gamma}\|=\sqrt{\gamma_1^2+\gamma_2^2+1}-\sqrt{\gamma_1^2+\gamma_2^2}, \qquad
\psi=\frac{1}{2}\,\mathrm{atan2}(\gamma_2,\gamma_1) \mod \pi .
\end{equation}
The spectral decomposition of $\bm{V}$ is
\begin{equation*}
\bm{V}=\bm{\mu}\bm{\mu}^\top+\rho\,\bm{v}_1\bm{v}_1^\top+\frac{1}{\rho}\,\bm{v}_2\bm{v}_2^\top, \quad
\bm{v}_1=\cos\psi\,\bm{\xi}_1+\sin\psi\,\bm{\xi}_2, \quad
\bm{v}_2=-\sin\psi\,\bm{\xi}_1+\cos\psi\,\bm{\xi}_2 .
\end{equation*}
When $\bm{\gamma}=\bm{0}$, we have $\rho=1$ and $\bm{V}=\bm{I}_3$, $\psi$ is not identifiable, and ESAG reduces to the rotationally symmetric isotropic angular Gaussian (IAG) distribution.

\subsection{Maximum likelihood estimation}\label{sec:mle}
Let $\bm{y}_1,\ldots,\bm{y}_n$ be a random sample from (\ref{eq:esag}) and define
\begin{equation*}
q_i=\bm{y}_i^\top\bm{V}^{-1}\bm{y}_i \quad\text{and}\quad
\alpha_i=\frac{k\,\bm{y}_i^\top\bm{\mu}}{\sqrt{q_i}}, \qquad i=1,\ldots,n.
\end{equation*}
Since $\bm{m}^\top\bm{m}=k^2$, the log--likelihood is
\begin{equation} \label{loglik}
\ell(\bm{\delta})=-n\log(2\pi)-\frac{nk^2}{2}-\frac{3}{2}\sum_{i=1}^n\log q_i
+\frac{1}{2}\sum_{i=1}^n\alpha_i^2+\sum_{i=1}^n\log M_2(\alpha_i),
\end{equation}
and is maximized numerically with respect to the unrestricted vector
\begin{equation*}
\bm{\delta}=\left(\log k,\theta,\varphi,\gamma_1,\gamma_2\right)^\top\in\R^5.
\end{equation*}

Let $\check{\bm{m}}=(\check m_1,\check m_2,\check m_3)^\top$ be the estimated mean vector of the IAG distribution. The starting values are
\begin{equation*}
\log k^{(0)}=\log\|\check{\bm{m}}\|, \quad
\theta^{(0)}=\arccos\frac{\check m_1}{\|\check{\bm{m}}\|}, \quad
\varphi^{(0)}=\mathrm{atan2}(\check m_3,\check m_2), \quad
\bm{\gamma}^{(0)}=\bm{0}.
\end{equation*}

We employ a numerical optimizer, command \texttt{optim} in \textit{R} using the BFGS algorithm \citep{nocedal2006} repeatedly, each time starting from the last estimates, until the increase of the log--likelihood (\ref{loglik}) is at most $10^{-6}$.

\subsection{The log--likelihood ratio test}\label{sec:lrt}
Let $\bm{y}_{j1},\ldots,\bm{y}_{jn_j}$, for $j=1,2$, be two independent random samples, where
\begin{equation*}
\bm{y}_{ji}\sim\mathrm{ESAG}\left(k_j\bm{\mu}_j,\bm{V}_j\right), \qquad i=1,\ldots,n_j,
\end{equation*}
and let $\ell_j(\cdot)$ denote the log--likelihood (\ref{loglik}) of the $j$-th sample. We wish to test $H_0:\bm{\mu}_1=\bm{\mu}_2$ against $H_1:\bm{\mu}_1\neq\bm{\mu}_2$. Throughout, a hat ($\hat{\ }$) denotes a maximum likelihood estimate under $H_1$ and a tilde ($\tilde{\ }$) a maximum likelihood estimate under $H_0$.

\paragraph{Estimation under $H_1$:} Under the alternative hypothesis the two samples share no parameters, so the log--likelihood is $\ell_1(\bm{\delta}_1)+\ell_2(\bm{\delta}_2)$, with $\bm{\delta}_j=\left(\log k_j,\theta_j,\varphi_j,\gamma_{j1},\gamma_{j2}\right)^\top$, and it is maximized by fitting the one-sample model separately to each sample. We denote the resulting estimates by
\begin{equation*}
\hat{\bm{\delta}}_j=\left(\log\hat k_j,\hat\theta_j,\hat\varphi_j,\hat\gamma_{j1},\hat\gamma_{j2}\right)^\top, \qquad j=1,2,
\end{equation*}
with $\hat{\bm{\mu}}_j$ obtained from $(\hat\theta_j,\hat\varphi_j)$ via (\ref{eq:mu}), and $\hat\rho_j$, $\hat\psi_j$ from $\hat{\bm{\gamma}}_j$ via (\ref{eq:rhopsi}). The maximized log--likelihood under $H_1$ is
\begin{equation*}
\hat{\ell}=\ell_1(\hat{\bm{\delta}}_1)+\ell_2(\hat{\bm{\delta}}_2).
\end{equation*}

\paragraph{Estimation under $H_0$:} Under the null hypothesis the mean direction $\bm{\mu}_1=\bm{\mu}_2=\bm{\mu}$, and hence $\bm{\xi}_1$ and $\bm{\xi}_2$, are common, whereas $k_j$, $\rho_j$ and $\psi_j$ are allowed to differ. $\bm{V}_j^{-1}$ is given by (\ref{eq:vinv}) with $\bm{\gamma}_j=(\gamma_{j1},\gamma_{j2})^\top$ and $\eta_j=\sqrt{\|\bm{\gamma}_j\|^2+1}-1$. Define
\begin{equation*}
q_{ji}=\bm{y}_{ji}^\top\bm{V}_j^{-1}\bm{y}_{ji} \quad\text{and}\quad
\alpha_{ji}=\frac{k_j\,\bm{y}_{ji}^\top\bm{\mu}}{\sqrt{q_{ji}}}.
\end{equation*}
By independence, the log--likelihood under $H_0$ is
\begin{equation*}
\ell_0(\bm{\delta})=\sum_{j=1}^2\left\{-n_j\log(2\pi)-\frac{n_jk_j^2}{2}
-\frac{3}{2}\sum_{i=1}^{n_j}\log q_{ji}
+\frac{1}{2}\sum_{i=1}^{n_j}\alpha_{ji}^2
+\sum_{i=1}^{n_j}\log M_2(\alpha_{ji})\right\},
\end{equation*}
which is maximized with respect to
\begin{equation*}
\bm{\delta}=\left(\theta,\varphi,\log k_1,\gamma_{11},\gamma_{12},\log k_2,\gamma_{21},\gamma_{22}\right)^\top\in\R^8.
\end{equation*}
We denote the resulting estimates by
\begin{equation*}
\tilde{\bm{\delta}}=\left(\tilde\theta,\tilde\varphi,\log\tilde k_1,\tilde\gamma_{11},\tilde\gamma_{12},\log\tilde k_2,\tilde\gamma_{21},\tilde\gamma_{22}\right)^\top,
\end{equation*}
with the common mean direction $\tilde{\bm{\mu}}$ obtained from $(\tilde\theta,\tilde\varphi)$ via (\ref{eq:mu}), and $\tilde\rho_j$, $\tilde\psi_j$ from $\tilde{\bm{\gamma}}_j$ via (\ref{eq:rhopsi}). The maximized log--likelihood under $H_0$ is $\tilde{\ell}=\ell_0(\tilde{\bm{\delta}})$. Let $\check{\bm{m}}_j$ be the IAG mean vector of the $j$-th sample, with $\check k_j=\|\check{\bm{m}}_j\|$ and $\check{\bm{\mu}}_j=\check{\bm{m}}_j/\check k_j$. Three starting values are used for $\bm{\mu}$,
\begin{equation*}
\bm{\mu}^{(0)}\in\left\{
\frac{n_1\check k_1\check{\bm{m}}_1+n_2\check k_2\check{\bm{m}}_2}{\left\|n_1\check k_1\check{\bm{m}}_1+n_2\check k_2\check{\bm{m}}_2\right\|},\
\check{\bm{\mu}}_1,\ \check{\bm{\mu}}_2\right\},
\end{equation*}
each combined with $k_j^{(0)}=\check k_j$ and $\bm{\gamma}_j^{(0)}=\bm{0}$. The optimization scheme of the one-sample case is applied to each of them, and the solution with the highest log--likelihood is retained. The log--likelihood ratio test statistic is
\begin{equation*}
\Lambda=2\left(\hat{\ell}-\tilde{\ell}\right)
=2\left[\ell_1(\hat{\bm{\delta}}_1)+\ell_2(\hat{\bm{\delta}}_2)-\ell_0(\tilde{\bm{\delta}})\right].
\end{equation*}
Under $H_0$, $\Lambda\overset{\cdot}{\sim}\chi^2_2$, where $\chi^2_2$ denotes the $\chi^2$ distribution with two degrees of freedom, since $H_0$ imposes two restrictions, $\theta_1=\theta_2$ and $\varphi_1=\varphi_2$.

\section{Asymptotic power of the ESAG--Likelihood ratio (LR) test}\label{sec:power}
Let $\alpha\in(0,1)$ denote the nominal level of the test and set $N=n_1+n_2$. The test rejects $H_0$ when $\Lambda>\chi^2_{2,1-\alpha}$, where $\chi^2_{2,1-\alpha}$ is the $(1-\alpha)$-quantile of the $\chi^2_2$ distribution. Since $P(\chi^2_2>x)=e^{-x/2}$, we have that $\chi^2_{2,1-\alpha}=-2\log\alpha$. Recall the definition of $f(\cdot\,;\bm{m},\bm{V})$ in \eqref{eq:esag},  and set $w$ to be the quantity denoted by $\alpha_i$ in Section~\ref{sec:mle}, to avoid a clash with the level $\alpha$. As in Section~\ref{sec:lrt}, $\hat\ell$ and $\tilde\ell$ are the maxima of the log--likelihoods over the unrestricted parameter vectors $\bm{\delta}_j\in\R^5$ and $\bm{\delta}\in\R^8$; if a maximum is not attained, it is read as a supremum. Lemma~\ref{lem:mle} in Appendix~\ref{app:lemma} shows that the maxima are attained with probability tending to one. The results of this section concern exact maxima, while the BFGS optimization of Sections~\ref{sec:mle} and~\ref{sec:lrt} are their corresponding numerical approximations. For an ESAG law with parameters $(k,\bm{\mu},\bm{V})$, the quantities $\rho\in(0,1]$, $\bm{v}_1$ and $\bm{v}_2$ are those defined in Section~\ref{sec:shape}, so that $\bm{V}=\bm{\mu}\bm{\mu}\T+\rho \bm{v}_1\bm{v}_1\T+\rho^{-1}\bm{v}_2\bm{v}_2\T$.

\begin{assumption}\label{ass}
$n_1,n_2\to\infty$ with $n_j/N\to\tau_j\in(0,1)$, $j=1,2$.
\end{assumption}
The local alternatives against which we quantify the power of the proposed test are defined next.
\begin{definition}\label{def:local}
Let $\bm{\mu}_1\in \mathbb S^2$ be as in \eqref{eq:mu} at $(\theta_1,\varphi_1)$, let $\bm{\xi}_1,\bm{\xi}_2$ be the vectors defined in Section~\ref{sec:cov} evaluated at $(\theta_1,\varphi_1)$, and let $\bm{\Xi}=(\bm{\xi}_1,\bm{\xi}_2)\in\R^{3\times2}$. For $\zeta\in[0,2\pi)$ and $\omega\in[0,\pi]$ define
\begin{gather*}
\bm{e}_\zeta=\bm{\Xi}(\cos\zeta,\sin\zeta)\T, \;\; \bm{\Omega}_\zeta=\bm{e}_\zeta\bm{\mu}_1\T-\bm{\mu}_1\bm{e}_\zeta\T,\\
\cR_\zeta(\omega)=\bm{I}_3+\sin\omega\,\bm{\Omega}_\zeta+(1-\cos\omega)\bm{\Omega}_\zeta^2=\exp(\omega\bm{\Omega}_\zeta).
\end{gather*}
The matrix $\cR_\zeta(\omega)$ is the rotation through the angle $\omega$ about the axis $\bm{\mu}_1\times \bm{e}_\zeta$, and $\cR_\zeta(\omega)\bm{\mu}_1=\cos\omega\,\bm{\mu}_1+\sin\omega\,\bm{e}_\zeta$, so that the angle between $\bm{\mu}_1$ and $\cR_\zeta(\omega)\bm{\mu}_1$ equals $\omega$. For $j=1,2$, let $\bm{V}_j$ be the matrix defined by  \eqref{eq:vinv} at $(\theta_1,\varphi_1)$ with $\bm{\gamma}=\bm{\gamma}_j$. For fixed $c\ge0$ and $\zeta\in[0,2\pi)$, the sequence of local alternatives $H_{1N}$ specifies two independent samples with
\[
\bm{y}_{1i}\overset{\mathrm{iid}}{\sim}\ESAG(k_1\bm{\mu}_1,\bm{V}_1),\ i=1,\dots,n_1,\;
\bm{y}_{2i}\overset{\mathrm{iid}}{\sim}\ESAG(k_2\bm{\mu}_{2N},\bm{V}_{2N}),\ i=1,\dots,n_2,
\]
where $k_j>0$ and $\bm{\gamma}_j\in\R^2$ are fixed and
\[
\bm{\mu}_{2N}=\cR_\zeta(\omega_N)\bm{\mu}_1,\; \bm{V}_{2N}=\cR_\zeta(\omega_N)\bm{V}_2\cR_\zeta(\omega_N)\T,\; \omega_N=\frac{c}{\sqrt N}.
\]
\end{definition}

Since $\bm{V}_2\bm{\mu}_1=\bm{\mu}_1$ and $|\bm{V}_2|=1$, we have $\bm{V}_{2N}\bm{\mu}_{2N}=\bm{\mu}_{2N}$ and $|\bm{V}_{2N}|=1$. Because $\ESAG(\bm{m},\bm{V})$ is the law of $\bm{x}/\|\bm{x}\|$ with $\bm{x}\sim N_3(\bm{m},\bm{V})$ \citep{paine2018}, the second population under $H_{1N}$ is the image of $\ESAG(k_2\bm{\mu}_1,\bm{V}_2)$ under the rotation $\cR_\zeta(\omega_N)$. Setting $c=0$ yields $H_0$ where $c$ measures the size and $\zeta$ measures the direction of the departure from $H_0$ on the tangent plane at $\bm{\mu}_1$.

Now, for $k>0$, $\rho>0$ and $\bm{x}=(x_0,x_1,x_2)\T\in \mathbb S^2$ set
\begin{gather*}
q=x_0^2+\frac{x_1^2}{\rho}+\rho x_2^2,\; w=\frac{kx_0}{\sqrt q},\;
h(w)=w+\frac{M_2'(w)}{M_2(w)},\; M_2'(w)=2\{w\Phi(w)+\phi(w)\},\\
f_{k,\rho}(\bm{x})=\frac{\exp\{(w^2-k^2)/2\}\,M_2(w)}{2\pi q^{3/2}},\;
\bar s(\bm{x};k,\rho)=3\Big(\frac1\rho-1\Big)\frac{x_0x_1}{q}+\frac{k\,h(w)\,x_1}{q^{3/2}}\Big(\frac{x_0^2+x_1^2}{\rho}+\rho x_2^2\Big),\\
a(k,\rho)=\int_{\mathbb S^2}\bar s(\bm{x};k,\rho)^2f_{k,\rho}(\bm{x})\,\sigma(d\bm{x}),
\end{gather*}
where $\sigma$ is the surface measure on $\mathbb S^2$; $f_{k,\rho}$ denotes the density  $f(\cdot\,;\bm{m},\bm{V})$ with $\bm{m}=k(1,0,0)\T$ and $\bm{V}=\diag(1,\rho,1/\rho)$. Let $(\rho_j,\psi_j)$ be obtained from $\bm{\gamma}_j$ by \eqref{eq:rhopsi}, let $\bm{T}_\psi$ denote the $2\times2$ rotation matrix with angle $\psi$, and define
\begin{gather*}
\cE_j=\bm{T}_{\psi_j}\diag\{a(k_j,\rho_j),\,a(k_j,1/\rho_j)\}\bm{T}_{\psi_j}\T,\;
\bm{\Sigma}=(\tau_1\cE_1)^{-1}+(\tau_2\cE_2)^{-1},\\
\Delta(\zeta)=(\cos\zeta,\sin\zeta)\,\bm{\Sigma}^{-1}(\cos\zeta,\sin\zeta)\T .
\end{gather*}
If $\bm{\gamma}_j=\bm{0}$, then $\rho_j=1$ and $\cE_j=a(k_j,1)\bm{I}_2$ for any $\psi_j$. Finally, $Q_1(a,b)=\int_b^\infty r\exp\{-(r^2+a^2)/2\}I_0(ar)\,dr$ is the Marcum $Q$-function, with $I_0$ the modified Bessel function of the first kind of order zero.

\begin{theorem}\label{thm:power}
Let Assumption~\ref{ass} hold.
\begin{enumerate}
\item[(i)] Under $H_{1N}$, $\Lambda\dto\chi^2_2(\nu)$ with noncentrality parameter $\nu=c^2\Delta(\zeta)$, and
\[
\lim_{N\to\infty}P\big(\Lambda>\chi^2_{2,1-\alpha}\big)=\beta(c,\zeta) \equiv Q_1\big(\sqrt\nu,\sqrt{-2\log\alpha}\,\big)
=\alpha\,e^{-\nu/2}\sum_{j=0}^\infty\frac{(\nu/2)^j}{j!}\sum_{i=0}^j\frac{(-\log\alpha)^i}{i!}.
\]
In particular, under every fixed null distribution $(c=0)$, $\Lambda\dto\chi^2_2$ and the rejection probability converges to $\alpha$.
\item[(ii)] $\bm{\Sigma}$ is positive definite. For fixed $\zeta$, $\beta(c,\zeta)$ is continuous and strictly increasing in $c\ge0$, with $\beta(0,\zeta)=\alpha$ and $\beta(c,\zeta)\to1$ as $c\to\infty$. For fixed $c$, as $\zeta$ ranges over $[0,2\pi)$, $\nu$ ranges over $[c^2\lambda_{\min}(\bm{\Sigma}^{-1}),\,c^2\lambda_{\max}(\bm{\Sigma}^{-1})]$. As $c \to 0^+$, $\beta(c,\zeta)=\alpha-\tfrac12\,\alpha\log\alpha\;c^2\Delta(\zeta)+O(c^4)$.
\item[(iii)] If the two samples are drawn from fixed ESAG distributions with $\bm{\mu}_1\neq\bm{\mu}_2$ (equivalently, $\bm{\mu}_2=\cR_\zeta(\omega)\bm{\mu}_1$ with $\omega\in(0,\pi]$), there exist constants $C_1,C_2>0$ such that $P(\Lambda\le\chi^2_{2,1-\alpha})\le C_1e^{-C_2N}$ for all $N$.
\end{enumerate}
\end{theorem}

\begin{remark}
For given $(n_1,n_2)$ and a given angle $\omega$ in radians, part (i) with $c=\sqrt N\,\omega$ and $\tau_j=n_j/N$ gives the approximation
\begin{gather*}
P\big(\Lambda>\chi^2_{2,1-\alpha}\big)\simeq P\big(\chi^2_2(\nu_N)>-2\log\alpha\big), \text{ where }\\
\nu_N=\omega^2(\cos\zeta,\sin\zeta)\big\{(n_1\cE_1)^{-1}+(n_2\cE_2)^{-1}\big\}^{-1}(\cos\zeta,\sin\zeta)\T .
\end{gather*}
\end{remark}
The following remark, highlights the facts that parts (i) and (ii) of Theorem~\ref{thm:power} remain valid under a second specification of $\bm{V}_{2N}$.
\begin{remark}\label{rem:V2}
Definition~\ref{def:local} rotates $\bm{V}_2$ together with the mean direction. Another option   is to take $\bm{V}_{2N}$ to be the matrix $\bm{V}$ defined by \eqref{eq:vinv} at $\bm{\mu}_{2N}$ with $\bm{\gamma}=\bm{\gamma}_2$ held fixed. If $\theta_1\in(0,\pi)$, this matrix differs from the first one only by a rotation about $\bm{\mu}_{2N}$ through an angle of order $N^{-1/2}$, and parts (i) and (ii) hold for it with the same $\nu$; the proof is given in Appendix A. For large $N$ the two matrices  coincide if $\zeta\in\{0,\pi\}$ or $\bm{\gamma}_2=\bm{0}$,  otherwise their power can differ in finite samples. Part (iii) covers both.
\end{remark}

The following notation is used in the proof of Theorem~\ref{thm:power} and in Appendix~\ref{app:lemma}. Steps A--E, which are referred to below, are those of the proof of Lemma~\ref{lem:mle}. Let $x_0=\bm{y}\T\bm{\mu}$ and $q=\bm{y}\T \bm{V}^{-1}\bm{y}$, so that $w=kx_0/\sqrt q$ and \eqref{eq:esag} becomes
\begin{equation}\label{eq:dens}
f(\bm{y};k\bm{\mu},\bm{V})=\frac{\exp\{(w^2-k^2)/2\}\,M_2(w)}{2\pi q^{3/2}} .
\end{equation}
With $\eta$ as in \eqref{eq:vinv}, put
\[
\bm{\Gamma}(\bm{\gamma})=\begin{pmatrix}\gamma_1&\gamma_2\\ \gamma_2&-\gamma_1\end{pmatrix}, \;\; \bm{G}_{\bm{\gamma}}=(1+\eta)\bm{I}_2+\bm{\Gamma}(\bm{\gamma}).
\]
Then \eqref{eq:vinv} and \eqref{eq:rhopsi} give
\begin{equation}\label{eq:vinvG}
\bm{V}^{-1}=\bm{\mu}\bm{\mu}\T+(\bm{\xi}_1,\bm{\xi}_2)\,\bm{G}_{\bm{\gamma}}\,(\bm{\xi}_1,\bm{\xi}_2)\T, \; \bm{G}_{\bm{\gamma}}=\bm{T}_\psi\diag(1/\rho,\rho)\bm{T}_\psi\T .
\end{equation}
Every symmetric positive definite $2\times2$ matrix $\bm{G}$ with $|\bm{G}|=1$ equals $\bm{G}_{\bm{\gamma}}$ for exactly one $\bm{\gamma}$, namely $\bm{\gamma}=((G_{11}-G_{22})/2,\,G_{12})\T$. Hence $\bm{\delta}\in\R^5$ describes every ESAG law.

\section{Simulation studies} \label{sims}
The simulation studies compare the proposed log--likelihood ratio test (ESAG--LR) against the bootstrap calibrated (using $B=999$ bootstrap samples) high concentration test (HCF), the vMF log--likelihood ratio test (vMF--LR), the heteroscedastic test (Het). We will not use the high concentration log--likelihood ratio test because it is nearly identical to HCF (without the correction) when $d=2$.

The paper deals with the two mean direction problem, $g=2$ and the tests are compared on the basis of the type I error (size of test) and type II error (power analysis). The number of repetitions was equal to $R=1,000$ and hence the Monte Carlo error for the type I error is equal to $\sqrt{0.05\times 0.95/1000}=0.0069$. This implies that a test will be claimed to be size correct if the estimated type I error falls within the $[0.049 - 1.96\sqrt{0.05\times 0.95/1000}, 0.051 + 1.96\sqrt{0.05\times 0.95/1000}] = [0.0355, 0.0645]$ interval.

The data were generated from two ESAG distributions, with unequal sample sizes. The $\kappa$ values were the same for both groups, or unequal, in which case the group with the smallest sample size had a smaller $\kappa$ value (less concentration means larger variance). For either case, the $\gamma s$ were left equal among the two groups or unequal. This design yields four different combinations. When investigating the type I error, the mean directions were equal. In the case of power, the angle between the two mean directions was equal to $\omega=(5^\circ,10^\circ,15^\circ,20^\circ)$.

Table \ref{sims0} presents the estimated type I error of the proposed ESAG--LR test and the bootstrap calibrated competitors, along with the sample sizes and the values of the $\gamma$ vectors. When the $\gamma$ vectors were both equal all tests were size correct, and the same is true for the case of unequal $\gamma$ vectors but with unequal concentrations also. Suprisingly enough, when the the $\gamma$ vectors are not the same, but the concentrations are equal the ESAG--LR was anti--conservative for the smallest sample size case.

\begin{table}[H]
\centering
\caption{Estimated type I error of the ESAG--LR test and the bootstrap calibrated competitors. In all cases $\bm{\mu}_1=\bm{\mu}_2=\left(0.770, 0.403, 0.495\right)^\top$. The number in bold  indicate that the estimated type I error exceeds the aforementioned intervals.}
\label{sims0}
\begin{tabular}{l|cccc|cccc}
\toprule
Sample sizes    & \multicolumn{4}{c}{$\kappa_1=\kappa_2=3,\bm{\gamma}_1=\bm{\gamma_2}=\left(1, 1\right)^\top$} &  \multicolumn{4}{c}{$\kappa_1=3, \kappa_2=7,\bm{\gamma}_1=\bm{\gamma_2}=\left(1, 1\right)^\top$} \\ \midrule
$(n_1,n_2)$  & ESAG--LR & HCF & vMF--LR & Het & ESAG--LR & HCF & vMF--LR & Het \\ \midrule
$(30, 40)$   & 0.061 & 0.052 & 0.053 & 0.052 & 0.055 & 0.048 & 0.048 & 0.047 \\
$(40, 50)$    & 0.062 & 0.045 & 0.044 & 0.047 & 0.063 & 0.051 & 0.053 & 0.055 \\
$(50, 60)$   & 0.049 & 0.057 & 0.054 & 0.058 & 0.065 & 0.050 & 0.051 & 0.053 \\
$(700, 100)$ & 0.057 & 0.060 & 0.058 & 0.061 & 0.060 & 0.058 & 0.065 & 0.063 \\
$(100, 150)$ & 0.047 & 0.045 & 0.046 & 0.044 & 0.048 & 0.045 & 0.046 & 0.045 \\ \midrule
Sample sizes & \multicolumn{4}{c}{$\kappa_1=\kappa_2=3,\bm{\gamma}_1=\left(2, -1\right)^\top, \bm{\gamma_2}=\left(-1, 2\right)^\top$} &  \multicolumn{4}{c}{$\kappa_1=3, \kappa_2 = 7, \bm{\gamma}_1=\left(2, -1\right)^\top, \bm{\gamma_2}=\left(-1, 2\right)^\top$} \\ \midrule
$(n_1,n_2)$  & ESAG--LR & HCF & vMF--LR & Het & ESAG--LR & HCF & vMF--LR & Het \\ \midrule
$(30, 40)$   & \textbf{0.074} & 0.056 & 0.056 & 0.061 & 0.054 & 0.040 & 0.041 & 0.038 \\
$(40, 50)$   & 0.054 & 0.050  & 0.047 & 0.048 & 0.059 & 0.050 & 0.049 & 0.050 \\
$(50, 60)$   & 0.061 & 0.047  & 0.046 & 0.048 & 0.056 & 0.057 & 0.048 & 0.050 \\
$(70, 100)$  & 0.060 & 0.047  & 0.048 & 0.051 & 0.051 & 0.048 & 0.052 & 0.045 \\
$(100, 150)$ & 0.054 & 0.066  & 0.065 & 0.069 & 0.055 & 0.050 & 0.046 & 0.050 \\
\bottomrule
\end{tabular}
\end{table}

Table \ref{sims1} contains the estimated power when the $\gamma$ vectors are equal across the two groups, and the $\kappa$ values are either equal or unequal. For the case of equal $\kappa$ values, when $\omega=5^\circ$, the estimated power of the ESAG--LR is higher than that of its competitors with the exception of when the sample sizes are $(700, 100)$, where ESAG--LR exhibited a lower power. When $\omega=10^\circ$, the estimated power of the ESAG--LR is always substantially higher that that of its competitors for all sample sizes considered. The ESAG--LR reaches 1 when $n_1=70$ and $n_2=100$, while the estimated power of the competing tests is still below that of the ESAG--LR with sample sizes equal to $n_1=40$ and $n_2=50$. When $\omega=15^\circ$, the estimated power of ESAG still rains higher for all sample sizes. Finally, when $\omega=20^\circ$, the estimated power of ESAG--LR is always 1, while its competitors require large sample sizes to reach this value.

For the case of unequal $\kappa$ values, when $\omega=5^\circ$, the estimated power of the ESAG--LR is higher than that of its competitors. When $\omega=10^\circ$, the estimated power of the ESAG--LR is always substantially higher that that of its competitors for the small to moderate sample sizes considered. Notably, for the small sample size, the power of ESAg--LR is more than 2.5 the power of the vMF--LR. The ESAG--LR reaches nearly 1 when $n_1=50$ and $n_2=60$, while the power of the competing tests is still below 0.97 even when $n_1=100$ and $n_2=150$. When $\omega=15^\circ$, the estimated power of ESAG still rains higher for all sample sizes and reaches 1 very fast. Finally, when $\omega=20^\circ$, the estimated power of ESAG--LR is always 1, while its competitors perform slightly worse in the small sample sizes.

\begin{table}[H]
\centering
\caption{Estimated power for various angles between the two mean directions, $\omega$, and equal $\bm{\gamma}$ vectors.}
\label{sims1}
\begin{tabular}{l|cccc|cccc}
\toprule
 & \multicolumn{8}{c}{$\bm{\gamma}_1=\bm{\gamma_2}=\left(1, 1\right)^\top$ and $\kappa_1=\kappa_2=3$} \\ \midrule
Sample sizes & \multicolumn{4}{c}{$\omega=5^\circ$} & \multicolumn{4}{c}{$\omega=10^\circ$} \\
\midrule
$(n_1,n_2)$  & ESAG--LR & HCF & vMF--LR & Het & ESAG--LR & HCF & vMF--LR & Het \\ \midrule
$(30, 40)$   & 0.118 & 0.115 & 0.109 & 0.113 & 0.839 & 0.195 & 0.183 & 0.192 \\
$(40, 50)$   & 0.135 & 0.104 & 0.111 & 0.112 & 0.935 & 0.266 & 0.275 & 0.268 \\
$(50, 60)$   & 0.134 & 0.122 & 0.121 & 0.125 & 0.983 & 0.366 & 0.369 & 0.370 \\
$(70, 100)$  & 0.176 & 0.186 & 0.188 & 0.190 & 1.000 & 0.648 & 0.641 & 0.657 \\
$(100, 150)$ & 0.267 & 0.229 & 0.235 & 0.237 & 1.000 & 0.912 & 0.918 & 0.919 \\ \midrule
Sample sizes & \multicolumn{4}{c}{$\omega=15^\circ$} & \multicolumn{4}{c}{$\omega=20^\circ$} \\
\midrule
$(n_1,n_2)$  & ESAG--LR & HCF & vMF--LR & Het & ESAG--LR & HCF & vMF--LR & Het \\ \midrule
$(30, 40)$   & 0.952 & 0.464 & 0.472 & 0.474 & 1.000 & 0.910 & 0.916 & 0.907 \\
$(40, 50)$   & 1.000 & 0.624 & 0.630 & 0.627 & 1.000 & 0.988 & 0.988 & 0.989 \\
$(50, 60)$   & 1.000 & 0.727 & 0.729 & 0.725 & 1.000 & 0.997 & 0.997 & 0.997 \\
$(70, 100)$  & 1.000 & 0.896 & 0.899 & 0.895 & 1.000 & 1.000 & 1.000 & 1.000 \\
$(100, 150)$ & 1.000 & 0.965 & 0.964 & 0.970 & 1.000 & 1.000 & 1.000 & 1.000 \\ \toprule
 & \multicolumn{8}{c}{$\bm{\gamma}_1=\bm{\gamma_2}=\left(1, 1\right)^\top$ and $\kappa_1=3,\kappa_2=7$} \\ \midrule
Sample sizes & \multicolumn{4}{c}{$\omega=5^\circ$} & \multicolumn{4}{c}{$\omega=10^\circ$} \\
\midrule
$(n_1,n_2)$  & ESAG--LR & HCF & vMF--LR & Het & ESAG--LR & HCF & vMF--LR & Het \\ \midrule
$(30, 40)$   & 0.157 & 0.110 & 0.114 & 0.107 & 0.905 & 0.341 & 0.345 & 0.336 \\
$(40, 50)$   & 0.212 & 0.166 & 0.171 & 0.163 & 0.964 & 0.443 & 0.443 & 0.442 \\
$(50, 60)$   & 0.223 & 0.198 & 0.197 & 0.195 & 0.988 & 0.609 & 0.603 & 0.607 \\
$(70, 100)$  & 0.322 & 0.235 & 0.237 & 0.236 & 0.998 & 0.809 & 0.809 & 0.806 \\
$(100, 150)$ & 0.414 & 0.311 & 0.306 & 0.309 & 0.999 & 0.965 & 0.963 & 0.966 \\ \midrule
Sample sizes & \multicolumn{4}{c}{$\omega=15^\circ$} & \multicolumn{4}{c}{$\omega=20^\circ$} \\
\midrule
$(n_1,n_2)$  & ESAG--LR & HCF & vMF--LR & Het & ESAG--LR & HCF & vMF--LR & Het \\ \midrule
$(30, 40)$   & 0.998 & 0.808 & 0.805 & 0.803 & 1.000 & 0.995 & 0.998 & 0.994 \\
$(40, 50)$   & 1.000 & 0.929 & 0.926 & 0.920 & 1.000 & 1.000 & 1.000 & 1.000 \\
$(50, 60)$   & 1.000 & 0.981 & 0.983 & 0.979 & 1.000 & 1.000 & 1.000 & 1.000 \\
$(70, 100)$  & 1.000 & 0.999 & 0.999 & 1.000 & 1.000 & 1.000 & 1.000 & 1.000 \\
$(100, 150)$ & 1.000 & 1.000 & 1.000 & 1.000 & 0.999 & 1.000 & 1.000 & 1.000 \\
\bottomrule
\end{tabular}
\end{table}

Table \ref{sims2} contains the estimated power when the $\gamma$ vectors are not equal across the two groups, and again, the $\kappa$ values are either equal or unequal. We remind that is in this case, the ESAG--LR test tended to reject at a higher rate than the nominal at the smallest sample size $(30, 40)$. For all cases considered here, the results are similar to the ones previously observed.

\begin{table}[H]
\centering
\caption{Estimated power for various angles between the two mean directions, $\omega$ and unequal $\bm{\gamma}$ vectors.}
\label{sims2}
\begin{tabular}{l|cccc|cccc}
\toprule
& \multicolumn{8}{c}{$\bm{\gamma}_1=\left(2, -1\right)^\top, \bm{\gamma_2}=\left(-1, 2\right)^\top$ and $\kappa_1=\kappa_2=3$} \\ \midrule
Sample sizes & \multicolumn{4}{c}{$\omega=5^\circ$} & \multicolumn{4}{c}{$\omega=10^\circ$} \\
\midrule
$(n_1,n_2)$  & ESAG--LR & HCF & vMF--LR & Het & ESAG--LR & HCF & vMF--LR & Het \\ \midrule
$(30, 40)$   & 0.135 & 0.102 & 0.100 & 0.101 & 0.448 & 0.240 & 0.232 & 0.239 \\
$(40, 50)$   & 0.140 & 0.096 & 0.099 & 0.100 & 0.582 & 0.298 & 0.309 & 0.298 \\
$(50, 60)$   & 0.171 & 0.122 & 0.116 & 0.120 & 0.682 & 0.403 & 0.398 & 0.405 \\
$(70, 100)$  & 0.219 & 0.173 & 0.176 & 0.171 & 0.871 & 0.567 & 0.565 & 0.569 \\
$(100, 150)$ & 0.313 & 0.200 & 0.202 & 0.204 & 0.972 & 0.772 & 0.773 & 0.772 \\ \midrule
Sample sizes & \multicolumn{4}{c}{$\omega=15^\circ$} & \multicolumn{4}{c}{$\omega=20^\circ$} \\
\midrule
$(n_1,n_2)$  & ESAG--LR & HCF & vMF--LR & Het & ESAG--LR & HCF & vMF--LR & Het \\ \midrule
$(30, 40)$   & 0.839 & 0.504 & 0.501 & 0.503 & 0.996 & 0.811 & 0.807 & 0.806 \\
$(40, 50)$   & 0.914 & 0.625 & 0.629 & 0.622 & 1.000 & 0.937 & 0.937 & 0.935 \\
$(50, 60)$   & 0.953 & 0.754 & 0.762 & 0.763 & 1.000 & 0.974 & 0.981 & 0.977 \\
$(70, 100)$  & 0.999 & 0.929 & 0.924 & 0.928 & 1.000 & 0.998 & 0.999 & 0.998 \\
$(100, 150)$ & 0.998 & 0.986 & 0.987 & 0.985 & 0.999 & 1.000 & 1.000 & 1.000 \\ \toprule
& \multicolumn{8}{c}{$\bm{\gamma}_1=\left(2, -1\right)^\top, \bm{\gamma_2}=\left(-1, 2\right)^\top$ and $\kappa_1=3,\kappa_2=7$} \\ \midrule
Sample sizes & \multicolumn{4}{c}{$\omega=5^\circ$} & \multicolumn{4}{c}{$\omega=10^\circ$} \\
\midrule
$(n_1,n_2)$  & ESAG--LR & HCF & vMF--LR & Het & ESAG--LR & HCF & vMF--LR & Het \\ \midrule
$(30, 40)$   & 0.238 & 0.112 & 0.115 & 0.112 & 0.526 & 0.284 & 0.297 & 0.290 \\
$(40, 50)$   & 0.307 & 0.122 & 0.125 & 0.120 & 0.654 & 0.418 & 0.419 & 0.411 \\
$(50, 60)$   & 0.354 & 0.146 & 0.144 & 0.144 & 0.704 & 0.481 & 0.475 & 0.472 \\
$(70, 100)$  & 0.505 & 0.175 & 0.175 & 0.175 & 0.883 & 0.667 & 0.662 & 0.658 \\
$(100, 150)$ & 0.640 & 0.244 & 0.241 & 0.248 & 0.972 & 0.838 & 0.832 & 0.830 \\ \midrule
Sample sizes & \multicolumn{4}{c}{$\omega=15^\circ$} & \multicolumn{4}{c}{$\omega=20^\circ$} \\
\midrule
$(n_1,n_2)$  & ESAG--LR & HCF & vMF--LR & Het & ESAG--LR & HCF & vMF--LR & Het \\ \midrule
$(30, 40)$   & 0.858 & 0.601 & 0.601 & 0.603 & 1.000 & 0.969 & 0.960 & 0.958 \\
$(40, 50)$   & 0.912 & 0.732 & 0.734 & 0.730 & 1.000 & 0.991 & 0.992 & 0.992 \\
$(50, 60)$   & 0.959 & 0.823 & 0.829 & 0.819 & 1.000 & 1.000 & 1.000 & 0.999 \\
$(70, 100)$  & 0.995 & 0.939 & 0.937 & 0.938 & 1.000 & 1.000 & 1.000 & 1.000 \\
$(100, 150)$ & 1.000 & 0.994 & 0.994 & 0.995 & 1.000 & 1.000 & 1.000 & 1.000 \\
\bottomrule
\end{tabular}
\end{table}

\section{Real data analysis: earthquake locations} \label{earthquakes}
\begin{figure}[H]
\centering
\includegraphics[scale = 0.6]{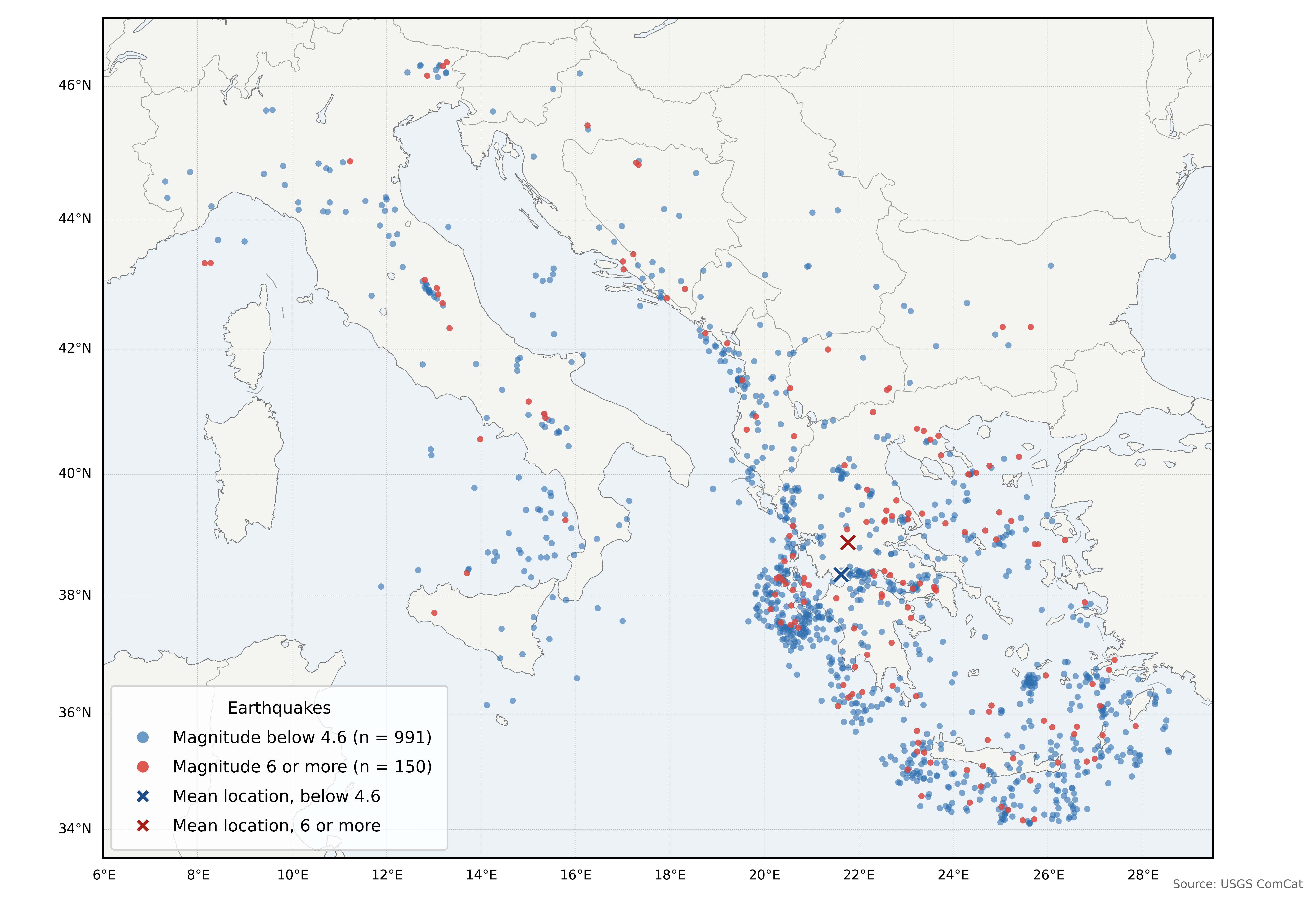}
\caption{Earthquakes in Italy, Malta and the Balkan countries (excluding Turkey and Romania), including events up to 100 km offshore during 1927--2026. The locations of the earthquakes with magnitude less than 4.6 Richter appear in blue, whereas the locations of the earthquakes with magnitude more than 6 Richter appear in red. The diagonal crosses show the mean directions of the two groups estimated by fitting the ESAG distribution to each group.}
\label{quakes}
\end{figure}

Earthquake data were obtained from the U.S. Geological Survey's ANSS Comprehensive Earthquake Catalog (ComCat; U.S. Geological Survey, 2017), accessed on 11 December 2026 via the FDSN event web service \citep{usgs2017comcat}, and are provided in the Electronic Supplementary Material. The two groups consist of the locations of earthquakes, with magnitude less than 4.6 Richter and with magnitude more than 6 Richter, and figure \ref{quakes} visualizes the data with colours denoting the two groups.

At first we fitted the ESAG distribution on either group and the estimates are presented in Table \ref{estimates}. The log--likelihood ratio test rejected the rotational symmetry for both groups ($p-\text{value} < 0.001$). We can see that the estimated parameters are close and especially the estimated mean directions. The angle between the two mean directions is equal to $0.54^\circ$ and the distance between the two estimated centers is nearly 61 km.

\begin{table}[H]
\centering
\caption{Estimated parameters of the ESAG distribution fitted to each group.}
\label{estimates}
\begin{tabular}{l|cccc}
\toprule
Group              & Mean location & $\kappa$ & $\left(\gamma_1, \gamma_2 \right)^\top$ & Log--likelihood   \\
                   & (Latitude, Longitude)  &         &         &     \\  \midrule
Below 4.6 Richter  &  $(38.355^\circ, 21.625^\circ)$  & 23.547  & (1.058, -0.308) & 3451.453 \\
Above 6 Richter    &  $(38.889^\circ, 21.768^\circ)$  & 23.044  & (0.923, -0.337) & 515.8737 \\
\bottomrule
\end{tabular}
\end{table}

\begin{figure}[!ht]
\centering
\includegraphics[scale = 0.6]{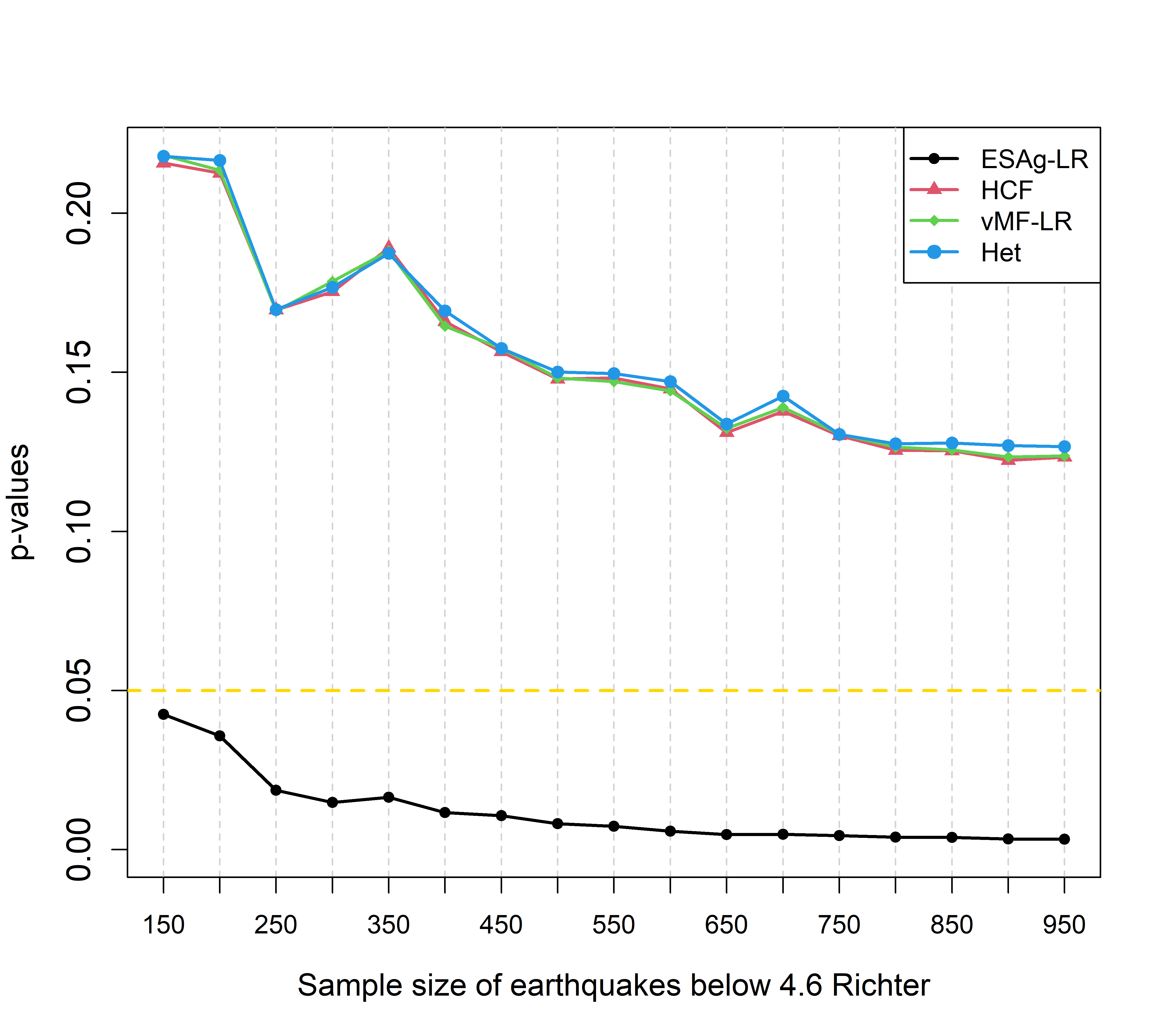}
\caption{Average $p$--values of the tests as a function of the subsample size for the earthquake locations.}
\label{pv}
\end{figure}

The ESAG--LRT produced a $p$--value equal to 0.0031, whereas its bootstrap calibrated opponents produced $p$--values higher than 0.05, and the same is true when the $p$--values were computed asymptotically. Since the sample sizes differ substantially, we run a small experiment as a validation. We selected random subsamples from the larger group (locations of earthquakes with magnitude less than 4.6 Richter) of various sizes, ranging from 150 up to 950, with a pace equal to 50. For each size we sampled a subsample and performed the ESAG--LR test and the bootstrap calibrated competing tests. We repeated this process 100 times and computed the average $p$--value for each test. Figure \ref{pv} visualizes the results of this exercise. When the subsample size is 150, the $p$--value of the ESAG--LR is close to 0.05, yet below it, and as the subsample size increases its $p$--value decreases at a slower rate. The trend is similar for the three competing tests, yet, their $p$--values are always well above the 0.05 threshold.

\section{Conclusions}
We proposed a simple but effective log--likelihood ratio test to compare the mean directions of two sample data on the sphere. We have a created the function \texttt{esag2test()} in the \textit{R} package \textsf{Directional} \citep{directional2026} to perform the ESAG--LR test. The simulation studies provided evidence that the test is size correct for moderate sample sizes, without assuming equal concentrations. Further its power is substantially higher than that of existing tests that assume the vMF distribution. The rationale of the test is also applicable to the case of the spherical elliptically symmetric projected Cauchy distribution \citep{tsagris2025}.

\appendix
\section{Proof of Theorem~\ref{thm:power}}
Write $\bm{\lambda}=(\log k,\bm{\gamma}\T)\T\in\R^3$ for the nuisance parameter of a population and $\bm{\lambda}_j^0=(\log k_j,\bm{\gamma}_j\T)\T$ for its true value in population $j$.

We first introduce coordinates centred at $\bm{\mu}_1$, in which the mean direction is described by a vector $\bm{u}\in\R^2$, with $\bm{u}=\bm{0}$ corresponding to $\bm{\mu}_1$, and $H_0$ and $H_{1N}$ take a simple form.

For $\bm{u}\in\R^2$ let $\cR(\bm{u})=\exp\{(\bm{\Xi} \bm{u})\bm{\mu}_1\T-\bm{\mu}_1(\bm{\Xi} \bm{u})\T\}$, so that $\cR(\omega(\cos\zeta,\sin\zeta)\T)=\cR_\zeta(\omega)$. Let $\bm{V}(\bm{\gamma})$ be the matrix $\bm{V}$ defined by \eqref{eq:vinvG} at $(\theta_1,\varphi_1)$, and let $f_0(\bm{y};\bm{\lambda})=f(\bm{y};k\bm{\mu}_1,\bm{V}(\bm{\gamma}))$. By the projected normal representation,
\[
f(\bm{y};\bm{u},\bm{\lambda}):=f_0\big(\cR(\bm{u})\T \bm{y};\bm{\lambda}\big), \; \bm{y}\in \mathbb S^2,
\]
is the density of $\ESAG\big(k\cR(\bm{u})\bm{\mu}_1,\,\cR(\bm{u})\bm{V}(\bm{\gamma})\cR(\bm{u})\T\big)$, and $\cR(\bm{u})\bm{V}(\bm{\gamma})^{-1}\cR(\bm{u})\T$ has the form \eqref{eq:vinvG} with mean direction $\cR(\bm{u})\bm{\mu}_1$ and frame $\cR(\bm{u})\bm{\Xi}$. Since $\bm{u}\mapsto\cR(\bm{u})\bm{\mu}_1$ is a smooth one-to-one map from
$\{\|\bm{u}\|<\pi\}$ onto $\mathbb S^2\setminus\{-\bm{\mu}_1\}$, with smooth inverse, and $\bm{\gamma}\mapsto \bm{G}_{\bm{\gamma}}$ is one-to-one onto the symmetric positive definite matrices with unit determinant, the parameter $(\bm{u},\bm{\lambda})\in\{\|\bm{u}\|<\pi\}\times\R^3$ describes, one-to-one, the ESAG laws with mean direction different from $-\bm{\mu}_1$.

In these coordinates $H_0$ is $\bm{u}_1=\bm{u}_2$ and, since $\bm{V}_2=\bm{V}(\bm{\gamma}_2)$, $H_{1N}$ is $(\bm{u}_1,\bm{\lambda}_1)=(\bm{0},\bm{\lambda}_1^0)$, $(\bm{u}_2,\bm{\lambda}_2)=(\bm{t}/\sqrt N,\bm{\lambda}_2^0)$ with $\bm{t}=c(\cos\zeta,\sin\zeta)\T$. Let $P_0$ denote the null law with $\bm{u}_1=\bm{u}_2=\bm{0}$ and nuisance parameters $\bm{\lambda}_1^0,\bm{\lambda}_2^0$. By Lemma~\ref{lem:mle} with $\bm{\mu}^*=\bm{\mu}_1$, the unrestricted and restricted maximum likelihood estimators exist with $P_0$-probability tending to one and converge in $P_0$-probability to the true values. Since $(\bm{u},\bm{\lambda})$ is a continuous function of $(\bm{m},\bm{V}^{-1})$ near the true values, the same holds for their coordinates $(\bm{u},\bm{\lambda})$. As $\Lambda$ depends only on the suprema of the log--likelihood over the two models, and not on their parametrization, we compute it in these coordinates. It is shown below that $H_{1N}$ is contiguous to $P_0$, so this is also justified with $H_{1N}$-probability tending to one.

Next, we establish the smoothness of the log-density and two consequences of it, (a) and (b) below, which are used in the expansion of $\Lambda$.

The function $\eta$ is $C^\infty$ in $\bm{\gamma}$, also at $\bm{\gamma}=\bm{0}$; $M_2>0$ is $C^\infty$; and $q\ge\rho>0$ on $\mathbb S^2$. Hence $\log f(\bm{y};\bm{u},\bm{\lambda})$ is $C^\infty$ in $(\bm{y},\bm{u},\bm{\lambda})$, and for every compact set $\mathcal C\subset\R^3$ it is bounded on $\mathbb S^2\times\{\|\bm{u}\|\le\pi\}\times\mathcal C$ together with all its partial derivatives in $(\bm{u},\bm{\lambda})$ up to order three. Consequently:
(a) differentiation under the integral sign is allowed, so the score has mean zero and $E[\nabla\log f\,\nabla\log f\T]=-E[\nabla^2\log f]$;
(b) for i.i.d.\ $\bm{y}_1,\bm{y}_2,\dots$, the sample means of $\log f$ and of each of its partial derivatives of order at most two converge almost surely to their expectations, uniformly over every compact set of parameters \citep[Example~19.8]{vandervaart1998}.

We now derive the scores for $\bm{u}$ and for the nuisance parameters at $\bm{u}=\bm{0}$, that is, when the mean direction is $\bm{\mu}_1$.

By \eqref{eq:dens} and since $h(w)=\frac{d}{dw}\{w^2/2+\log M_2(w)\}$, the derivative $\partial$ in any direction of the parameter space satisfies
\begin{equation}\label{eq:Dlog}
\partial\log f=-k\,\partial k-\frac32\,\frac{\partial q}{q}+h(w)\,\partial w .
\end{equation}
Let $\bm{z}=\bm{\Xi}\T \bm{y}\in\R^2$. At $\bm{u}=\bm{0}$, $x_0=\bm{\mu}_1\T \bm{y}$ and $q=x_0^2+\bm{z}\T \bm{G}_{\bm{\gamma}} \bm{z}$. Since $\cR(\bm{u})\T=\bm{I}_3-(\bm{\Xi} \bm{u})\bm{\mu}_1\T+\bm{\mu}_1(\bm{\Xi} \bm{u})\T+O(\|\bm{u}\|^2)$, replacing $\bm{y}$ by $\cR(\bm{u})\T\bm{y}$ changes $(x_0,\bm{z})$ to $(x_0+\bm{u}\T \bm{z},\ \bm{z}-x_0\bm{u})+O(\|\bm{u}\|^2)$. Hence, at $\bm{u}=\bm{0}$,
\[
\partial_{\bm{u}} q=2x_0(\bm{I}_2-\bm{G}_{\bm{\gamma}})\bm{z}, \; \partial_{\bm{u}} w=k\,q^{-3/2}\{(\bm{z}\T \bm{G}_{\bm{\gamma}} \bm{z})\bm{I}_2+x_0^2\bm{G}_{\bm{\gamma}}\}\bm{z} ,
\]
and \eqref{eq:Dlog} gives the score for $\bm{u}$,
\begin{equation}\label{eq:score-u}
\bm{s}(\bm{y};\bm{\lambda})=\frac{3x_0}{q}(\bm{G}_{\bm{\gamma}}-\bm{I}_2)\bm{z}+\frac{k\,h(w)}{q^{3/2}}\{(\bm{z}\T \bm{G}_{\bm{\gamma}} \bm{z})\bm{I}_2+x_0^2\bm{G}_{\bm{\gamma}}\}\bm{z},
\end{equation}
and the scores for the nuisance parameters,
\begin{equation}\label{eq:score-l}
s_{\log k}=w\,h(w)-k^2,\; s_{\gamma_i}=-\{3+w\,h(w)\}\,\frac{\bm{z}\T(\partial \bm{G}_{\bm{\gamma}}/\partial\gamma_i)\bm{z}}{2q},\quad i=1,2 .
\end{equation}

Next, we show that the Fisher information for $(\bm{u},\bm{\lambda})$ at $\bm{u}=\bm{0}$ is block-diagonal, and that its block for $\bm{u}$, evaluated at $\bm{\lambda}_j^0$, is the matrix $\cE_j$.

Let $\bm{s}_{\bm{\lambda}}=(s_{\log k},s_{\gamma_1},s_{\gamma_2})\T$ and let $\bm{\mathcal I}(\bm{\lambda})$ be the Fisher information for $(\bm{u},\bm{\lambda})$ at $(\bm{0},\bm{\lambda})$. The rotation $\bm{y}\mapsto(2\bm{\mu}_1\bm{\mu}_1\T-\bm{I}_3)\bm{y}$ maps $(x_0,\bm{z})$ to $(x_0,-\bm{z})$ and leaves $q$, $w$ and therefore $f_0(\cdot\,;\bm{\lambda})$ unchanged. By \eqref{eq:score-u}--\eqref{eq:score-l}, $\bm{s}$ is odd and $\bm{s}_{\bm{\lambda}}$ is even under this map, so $E[\bm{s}\,\bm{s}_{\bm{\lambda}}\T]=\bm{0}$ and
\begin{equation}\label{eq:info}
\bm{\mathcal I}(\bm{\lambda})=\diag\{\cE(\bm{\lambda}),\cK(\bm{\lambda})\},\; \cE(\bm{\lambda})=E[\bm{s}\bm{s}\T],\; \cK(\bm{\lambda})=E[\bm{s}_{\bm{\lambda}} \bm{s}_{\bm{\lambda}}\T].
\end{equation}
Put $(x_1,x_2)\T=\bm{T}_\psi\T \bm{z}$. By \eqref{eq:vinvG}, the vector $(x_0,x_1,x_2)\T$ has density $f_{k,\rho}$ with respect to $\sigma$, and \eqref{eq:score-u} becomes $\bm{s}=\bm{T}_\psi(\tilde s_1,\tilde s_2)\T$ with
\[
\tilde s_1=\bar s(x_0,x_1,x_2;k,\rho),\; \tilde s_2=\bar s(x_0,x_2,x_1;k,1/\rho).
\]
The density $f_{k,\rho}$ is invariant under $x_1\mapsto-x_1$, under which $\tilde s_1$ is odd and $\tilde s_2$ is even, so $E[\tilde s_1\tilde s_2]=0$. Moreover $E[\tilde s_1^2]=a(k,\rho)$ and, since $f_{k,\rho}(x_0,x_1,x_2)=f_{k,1/\rho}(x_0,x_2,x_1)$, $E[\tilde s_2^2]=a(k,1/\rho)$. Hence $\cE(\bm{\lambda}_j^0)=\cE_j$.

We now show that the Fisher information is nonsingular. This proves the first claim of Theorem~\ref{thm:power}(ii) and guarantees that the inverses used below exist.

Suppose that $\dot{\bm{\vartheta}}=(\dot {\bm{u}},\dot l,\dot{\bm{\gamma}})$, with $\dot l$ the component in the direction of $\log k$, satisfies $\dot{\bm{\vartheta}}\T\bm{\mathcal I}(\bm{\lambda})\dot{\bm{\vartheta}}=0$; we show that $\dot{\bm{\vartheta}}=\bm{0}$. Let $\partial$ denote differentiation at $(\bm{0},\bm{\lambda})$ in the direction $\dot{\bm{\vartheta}}$. Since $f>0$ on $\mathbb S^2$, $\partial\log f$ vanishes $\sigma$-almost everywhere and, being continuous, for every $\bm{y}\in \mathbb S^2$. For every parameter value, $q$ is even and $w$ is odd in $\bm{y}$; hence so are $\partial q$ and $\partial w$. Evaluating \eqref{eq:Dlog} at $\bm{y}$ and at $-\bm{y}$ and subtracting gives $\{h(w)+h(-w)\}\,\partial w=0$, so $\partial w\equiv0$ by Step A. Then \eqref{eq:Dlog} gives $\partial q/q\equiv-\frac23k\,\partial k$, that is, $\bm{y}\T(\partial \bm{V}^{-1}+\frac23k\,\partial k\,\bm{V}^{-1})\bm{y}=0$ on $\mathbb S^2$, so $\partial \bm{V}^{-1}=-\frac23k\,\partial k\,\bm{V}^{-1}$. Since $|\bm{V}^{-1}|\equiv1$, $0=\partial\log|\bm{V}^{-1}|=\tr(\bm{V}\,\partial \bm{V}^{-1})=-2k\,\partial k$. Hence $\partial k=k\dot l=0$, so $\dot l=0$, $\partial \bm{V}^{-1}=\bm{0}$ and $\partial q=0$. Therefore $0=\partial w=k\,\bm{y}\T\partial\bm{\mu}/\sqrt q$ for all $\bm{y}$, which gives $\bm{0}=\partial\bm{\mu}=\bm{\Xi}\dot {\bm{u}}$ and $\dot {\bm{u}}=\bm{0}$. Finally, $\bm{0}=\partial \bm{V}^{-1}=\bm{\Xi}\,(\partial\bm{G}_{\bm{\gamma}})\,\bm{\Xi}\T$ gives $\partial\bm{G}_{\bm{\gamma}}=\bm{0}$, and $\dot{\bm{\gamma}}=\bm{0}$ because $\bm{\gamma}$ is a linear function of the entries of $\bm{G}_{\bm{\gamma}}$. Hence $\bm{\mathcal I}(\bm{\lambda})$ is positive definite, and so are $\cE_j$, $\cK_j:=\cK(\bm{\lambda}_j^0)$ and $\bm{\Sigma}$.

We now expand $\Lambda$ under $P_0$ and show that it is asymptotically equivalent to a quadratic form in a single two-dimensional vector $\bm{D}_N$, in which the nuisance scores do not appear.

Let $\bm{\vartheta}=(\bm{u}_1\T,\bm{u}_2\T,\bm{\lambda}_1\T,\bm{\lambda}_2\T)\T\in\R^{10}$, $\ell(\bm{\vartheta})=\ell_1(\bm{u}_1,\bm{\lambda}_1)+\ell_2(\bm{u}_2,\bm{\lambda}_2)$, let $\bm{\vartheta}_0$ be the value of $\bm{\vartheta}$ under $P_0$, and put
\[
\bm{Z}_j=\frac{1}{\sqrt N}\sum_{i=1}^{n_j}\bm{s}(\bm{y}_{ji};\bm{\lambda}_j^0), \; \bm{W}_j=\frac{1}{\sqrt N}\sum_{i=1}^{n_j}\bm{s}_{\bm{\lambda}}(\bm{y}_{ji};\bm{\lambda}_j^0),\; \bm{A}_j=\tau_j\cE_j .
\]
Then $\bm{S}_N:=N^{-1/2}\nabla\ell(\bm{\vartheta}_0)=(\bm{Z}_1\T,\bm{Z}_2\T,\bm{W}_1\T,\bm{W}_2\T)\T$. Under $P_0$ the summands are bounded, centred and independent, with covariance matrix $\bm{\mathcal I}(\bm{\lambda}_j^0)$ in sample $j$, so by \eqref{eq:info} and the multivariate central limit theorem
\[
\bm{S}_N\dto N_{10}(\bm{0},\bm{J}),\qquad \bm{J}=\diag(\bm{A}_1,\bm{A}_2,\tau_1\cK_1,\tau_2\cK_2),
\]
and $\bm{J}$ is positive definite because $\bm{\mathcal I}(\bm{\lambda}_1^0)$ and $\bm{\mathcal I}(\bm{\lambda}_2^0)$ are. By (a), (b) and continuity, $-N^{-1}\nabla^2\ell(\bm{\vartheta}_N)\pto \bm{J}$ for every sequence $\bm{\vartheta}_N\pto\bm{\vartheta}_0$.

By the consistency shown above, with probability tending to one the unrestricted estimator $\hat{\bm{\vartheta}}$ is an interior point with $\nabla\ell(\hat{\bm{\vartheta}})=\bm{0}$. A row-wise mean value expansion of $\nabla\ell$ around $\bm{\vartheta}_0$ gives $\sqrt N(\hat{\bm{\vartheta}}-\bm{\vartheta}_0)=\bm{J}^{-1}\bm{S}_N+o_p(1)$, and a second-order expansion of $\ell$ around $\bm{\vartheta}_0$ gives
\[
2\{\ell(\hat{\bm{\vartheta}})-\ell(\bm{\vartheta}_0)\}=\bm{S}_N\T \bm{J}^{-1}\bm{S}_N+o_p(1).
\]
The null model is $\{\bm{\vartheta}=\bm{\Pi}\bm{\varsigma}:\ \bm{\varsigma}=(\bm{v}\T,\bm{\lambda}_1\T,\bm{\lambda}_2\T)\T\in\R^8\}$, where $\bm{\Pi}$ is the $10\times8$ matrix with $\bm{\Pi}\bm{\varsigma}=(\bm{v}\T,\bm{v}\T,\bm{\lambda}_1\T,\bm{\lambda}_2\T)\T$. The same argument applied to $\bm{\varsigma}\mapsto\ell(\bm{\Pi}\bm{\varsigma})$, whose normalized score and Hessian at the true value are $\bm{\Pi}\T \bm{S}_N$ and $-\bm{\Pi}\T \bm{J}\bm{\Pi}+o_p(1)$, gives
\[
2\{\ell(\tilde{\bm{\vartheta}})-\ell(\bm{\vartheta}_0)\}=\bm{S}_N\T\bm{\Pi}(\bm{\Pi}\T \bm{J}\bm{\Pi})^{-1}\bm{\Pi}\T \bm{S}_N+o_p(1).
\]
Since $\bm{\Pi}\T \bm{J}\bm{\Pi}=\diag(\bm{A}_1+\bm{A}_2,\tau_1\cK_1,\tau_2\cK_2)$ and $\bm{\Pi}\T \bm{S}_N=((\bm{Z}_1+\bm{Z}_2)\T,\bm{W}_1\T,\bm{W}_2\T)\T$, the terms in $\bm{W}_1,\bm{W}_2$ cancel in the difference and
\[
\Lambda=\bm{Z}_1\T \bm{A}_1^{-1}\bm{Z}_1+\bm{Z}_2\T \bm{A}_2^{-1}\bm{Z}_2-(\bm{Z}_1+\bm{Z}_2)\T\bm{A}_+^{-1}(\bm{Z}_1+\bm{Z}_2)+o_p(1),\qquad \bm{A}_+=\bm{A}_1+\bm{A}_2 .
\]
Let $\bm{X}=\bm{A}_1^{-1}\bm{Z}_1$ and $\bm{D}_N=\bm{A}_1^{-1}\bm{Z}_1-\bm{A}_2^{-1}\bm{Z}_2$. Substituting $\bm{Z}_1=\bm{A}_1\bm{X}$ and $\bm{Z}_2=\bm{A}_2(\bm{X}-\bm{D}_N)$, the terms containing $\bm{X}$ cancel, and the leading term equals $\bm{D}_N\T(\bm{A}_2-\bm{A}_2\bm{A}_+^{-1}\bm{A}_2)\bm{D}_N=\bm{D}_N\T \bm{A}_2\bm{A}_+^{-1}\bm{A}_1\bm{D}_N$. Since $\bm{A}_2\bm{A}_+^{-1}\bm{A}_1=(\bm{A}_1^{-1}\bm{A}_+\bm{A}_2^{-1})^{-1}=(\bm{A}_1^{-1}+\bm{A}_2^{-1})^{-1}=\bm{\Sigma}^{-1}$,
\begin{equation}\label{eq:Lambda-D}
\Lambda=\bm{D}_N\T\bm{\Sigma}^{-1}\bm{D}_N+o_p(1) .
\end{equation}

Next, we use Le Cam's first and third lemmas to derive the limit distribution of $\Lambda$ under $H_{1N}$, and then prove the claim of Remark~\ref{rem:V2}.

By a second-order expansion of $\ell_2$ in $\bm{u}_2$, as above, the log--likelihood ratio of $H_{1N}$ to $P_0$ satisfies, under $P_0$,
\[
L_N=\ell_2(\bm{t}/\sqrt N,\bm{\lambda}_2^0)-\ell_2(\bm{0},\bm{\lambda}_2^0)=\bm{t}\T \bm{Z}_2-\tfrac12\,\bm{t}\T \bm{A}_2\bm{t}+o_p(1).
\]
Hence $(\bm{S}_N,L_N)$ is asymptotically normal under $P_0$, with $L_N\dto N(-\frac12\bm{t}\T \bm{A}_2\bm{t},\,\bm{t}\T \bm{A}_2\bm{t})$ and asymptotic covariance between $\bm{S}_N$ and $L_N$ equal to $(\bm{0}\T,(\bm{A}_2\bm{t})\T,\bm{0}\T,\bm{0}\T)\T$. By Le Cam's first lemma (\citealp{lecam1960}; \citealp[Lemma~6.4]{vandervaart1998}), $H_{1N}$ is contiguous to $P_0$, so \eqref{eq:Lambda-D} also holds under $H_{1N}$. By Le Cam's third lemma \citep[Example~6.7]{vandervaart1998}, under $H_{1N}$,
\[
\bm{S}_N\dto N_{10}\big((\bm{0}\T,(\bm{A}_2\bm{t})\T,\bm{0}\T,\bm{0}\T)\T,\,\bm{J}\big), \text{ hence }  \bm{D}_N\dto N_2(-\bm{t},\bm{\Sigma}),
\]
since $\bm{\Sigma}=\bm{A}_1^{-1}+\bm{A}_2^{-1}$. By \eqref{eq:Lambda-D} and the continuous mapping theorem,
\begin{equation}\label{eq:limit}
\Lambda\dto\chi^2_2\big(\bm{t}\T\bm{\Sigma}^{-1}\bm{t}\big)=\chi^2_2\big(c^2\Delta(\zeta)\big).
\end{equation}

It remains to consider the second option for $\bm{V}_{2N}$ in Remark~\ref{rem:V2}. Let $\bm{\Xi}_N$ be the matrix $(\bm{\xi}_1,\bm{\xi}_2)$ at $\bm{\mu}_{2N}$; since $\sin\theta_1>0$, it is a smooth function of $\bm{\mu}_{2N}$ near $\bm{\mu}_1$. The columns of $\bm{\Xi}_N$ and of $\cR(\bm{t}/\sqrt N)\bm{\Xi}$ are orthonormal bases, with the same orientation, of the plane orthogonal to $\bm{\mu}_{2N}$, so $\bm{\Xi}_N=\cR(\bm{t}/\sqrt N)\bm{\Xi} \bm{T}_{\chi_N}$ for some angle $\chi_N\to0$. By \eqref{eq:mu}, the $\varphi$-coordinate of $\bm{\mu}_{2N}$ is $\varphi_1+N^{-1/2}c\sin\zeta/\sin\theta_1+O(N^{-1})$. Since $\partial\bm{\xi}_1/\partial\theta=-\bm{\mu}$ and $\partial\bm{\xi}_1/\partial\varphi=\cos\theta\,\bm{\xi}_2$, and since $\bm{\xi}_2\T\{\cR(\bm{t}/\sqrt N)-\bm{I}_3\}\bm{\xi}_1=O(N^{-1})$ at $(\theta_1,\varphi_1)$,
\[
\chi_N=N^{-1/2}c\,\sin\zeta\cot\theta_1+O(N^{-1}).
\]
Because $\bm{T}_\chi\bm{\Gamma}(\bm{\gamma})\bm{T}_\chi\T=\bm{\Gamma}(\bm{T}_{2\chi}\bm{\gamma})$, the matrix $\bm{V}$ defined by \eqref{eq:vinvG} at $\bm{\mu}_{2N}$ with $\bm{\gamma}=\bm{\gamma}_2$ equals
\[
\cR(\bm{t}/\sqrt N)\,\bm{V}(\bm{T}_{2\chi_N}\bm{\gamma}_2)\,\cR(\bm{t}/\sqrt N)\T .
\]
The alternative is therefore $(\bm{u}_1,\bm{\lambda}_1)=(\bm{0},\bm{\lambda}_1^0)$, $(\bm{u}_2,\bm{\lambda}_2)=(\bm{t}/\sqrt N,\bm{\lambda}_2^0+\bm{b}_N/\sqrt N)$, where
\[
\bm{b}_N\to \bm{b}=2c\,\sin\zeta\cot\theta_1\,(0,-\gamma_{22},\gamma_{21})\T,\qquad \bm{\gamma}_2=(\gamma_{21},\gamma_{22})\T .
\]
Since $\bm{J}$ is block-diagonal, the log--likelihood ratio to $P_0$ is now
\[
L_N=\bm{t}\T \bm{Z}_2+\bm{b}\T \bm{W}_2-\tfrac12\,\bm{t}\T \bm{A}_2\bm{t}-\tfrac12\,\tau_2\,\bm{b}\T\cK_2\bm{b}+o_p(1).
\]
As before, the alternative is contiguous to $P_0$, and under it the limit of $\bm{S}_N$ changes only in the mean of its component $\bm{W}_2$, which becomes $\tau_2\cK_2\bm{b}$. As $\bm{D}_N$ depends only on $\bm{Z}_1$ and $\bm{Z}_2$, the limits of $\bm{D}_N$ and $\Lambda$ are the same as above.

We now obtain the asymptotic power from \eqref{eq:limit} and prove parts (i) and (ii).

The limit distribution is continuous, so $P(\Lambda>-2\log\alpha)\to P(\chi^2_2(\nu)>-2\log\alpha)$. The square root of a $\chi^2_2(\nu)$ variable has density $r\exp\{-(r^2+\nu)/2\}I_0(\sqrt\nu\,r)$, $r>0$, which gives the expression with $Q_1$. Moreover, $\chi^2_2(\nu)$ is a Poisson$(\nu/2)$ mixture of $\chi^2_{2j+2}$ distributions and $P(\chi^2_{2j+2}>-2\log\alpha)=p_j:=\alpha\sum_{i=0}^{j}(-\log\alpha)^i/i!$, so
\[
\beta(c,\zeta)=\sum_{j=0}^\infty\pi_j(\nu/2)\,p_j,\qquad \pi_j(x)=e^{-x}\frac{x^j}{j!},
\]
which is the series in (i); $c=0$ gives $\beta=p_0=\alpha$. This proves (i).

For (ii), $\bm{\Sigma}$ is positive definite, so $\Delta(\zeta)\ge\lambda_{\min}(\bm{\Sigma}^{-1})>0$ and $\nu=c^2\Delta(\zeta)$ is continuous and strictly increasing in $c$. Since $\frac{d}{dx}\pi_j(x)=\pi_{j-1}(x)-\pi_j(x)$ with $\pi_{-1}\equiv0$,
\[
\frac{d\beta}{d(\nu/2)}=\sum_{j=0}^\infty\pi_j(\nu/2)\,(p_{j+1}-p_j)=\sum_{j=0}^\infty\pi_j(\nu/2)\,\alpha\,\frac{(-\log\alpha)^{j+1}}{(j+1)!}>0,
\]
so $\beta$ is strictly increasing in $c$, and $\beta\to1$ as $c\to\infty$ because $\chi^2_2(\nu)\to\infty$ in probability as $\nu\to\infty$. The range of $\nu$ over $\zeta$ follows from the Rayleigh quotient of $\bm{\Sigma}^{-1}$ on the unit circle. Finally, $\beta$ is an entire function of $\nu$ whose derivative with respect to $\nu/2$ at $\nu=0$ equals $p_1-p_0=-\alpha\log\alpha$, so $\beta=\alpha-\frac12\alpha\log\alpha\,\nu+O(\nu^2)$.

Finally, we prove part (iii). We show that, when $\bm{\mu}_1\neq\bm{\mu}_2$, the null model stays at a positive Kullback--Leibler distance from the true distributions, so that $\Lambda$ grows at least linearly in $N$, except on an event of exponentially small probability.

In the notation of Step E, let $\bm{\vartheta}_j^*=(k_j\bm{\mu}_j,\bm{V}_j^{-1})$ be the true parameter of sample $j$ and $\bar\ell_j(\bm{\vartheta})=E\log f(\bm{y}_{j1};\bm{\vartheta})$, so that $\bar\ell_j^*=\bar\ell_j(\bm{\vartheta}_j^*)$. Choose $\bar k\ge\max_jk_j$ and $\underline\rho\le\min_j\rho_j$ such that \eqref{eq:L3} holds for the present true laws. Let $\cP$ be the compact set of Step D for these constants, and $\cP_0\subset\cP^2$ the closure of the set of pairs in $\cP^2$ with a common mean direction. Put
\[
\mathcal D_N=\max_{j=1,2}\ \sup_{\bm{\vartheta}\in\cP}\Big|\frac{1}{n_j}\sum_{i=1}^{n_j}\log f(\bm{y}_{ji};\bm{\vartheta})-\bar\ell_j(\bm{\vartheta})\Big|,\qquad
\Upsilon_N=\min_{(\bm{\vartheta}_1,\bm{\vartheta}_2)\in\cP_0}\ \sum_{j=1}^2r_j\KL\big(f_j^*\,\|\,f(\cdot\,;\bm{\vartheta}_j)\big).
\]
For large $N$, by \eqref{eq:L2} and \eqref{eq:L3}, on $\mathcal A^{(1)}_{n_1}\cap\mathcal A^{(2)}_{n_2}$ every pair of parameter values outside $\cP^2$ has $N^{-1}\ell\le\sum_jr_j\bar\ell_j^*-2$. Since $\bar\ell_j^*-\bar\ell_j(\bm{\vartheta})=\KL(f_j^*\|f(\cdot\,;\bm{\vartheta}))$, we obtain
\[
\frac1N\sup_{H_1}\ell\ \ge\ \sum_jr_j\bar\ell_j^*-\mathcal D_N,\qquad
\frac1N\sup_{H_0}\ell\ \le\ \sum_jr_j\bar\ell_j^*-\min\{\Upsilon_N-\mathcal D_N,\,2\},
\]
and hence $\Lambda\ge2N(\min\{\Upsilon_N,2\}-2\mathcal D_N)$. The Kullback--Leibler divergences are bounded and continuous on $\cP$, so $\Upsilon_N\to\Upsilon$, the same minimum with weights $\tau_j$, which is attained. If $\Upsilon=0$, both divergences vanish at the minimizer, because $\tau_1,\tau_2>0$, so by Step A the minimizer is $(\bm{\vartheta}_1^*,\bm{\vartheta}_2^*)$. As a point of $\cP_0$ with $k_1,k_2>0$, it has a common mean direction, which contradicts $\bm{\mu}_1\neq\bm{\mu}_2$. Thus $\Upsilon>0$; put $\upsilon=\min\{\Upsilon,2\}$.

Since \eqref{eq:dens} is smooth in $(\bm{m},\bm{V}^{-1})$ on an open set containing $\cP$, there is $b_0<\infty$ with $|\log f(\bm{y};\bm{\vartheta})|\le b_0$ and $|\log f(\bm{y};\bm{\vartheta})-\log f(\bm{y};\bm{\vartheta}')|\le b_0\|\bm{\vartheta}-\bm{\vartheta}'\|$ for all $\bm{y}\in \mathbb S^2$ and $\bm{\vartheta},\bm{\vartheta}'\in\cP$. Let $\mathcal N$ be a finite set such that every point of $\cP$ is within distance $h_0=\upsilon/(32b_0)$ of $\mathcal N$. By Hoeffding's inequality and the union bound, the probability that some $\bm{\vartheta}\in\mathcal N$ and some $j$ give a deviation larger than $\upsilon/16$ is at most $4|\mathcal N|\exp\{-\min_jn_j\,\upsilon^2/(512b_0^2)\}$; on the complementary event, $\mathcal D_N\le\upsilon/16+2b_0h_0=\upsilon/8$. Together with the bound for $P(\mathcal A_n^c)$ in Step C and $\min_jn_j\ge N\min_j\tau_j/2$ for large $N$, this shows that the event $\mathcal G_N=\mathcal A^{(1)}_{n_1}\cap\mathcal A^{(2)}_{n_2}\cap\{\mathcal D_N\le\upsilon/8\}$ satisfies $P(\mathcal G_N^c)\le C_1'e^{-C_2N}$. Let $N_0$ be such that \eqref{eq:L3}, $\Upsilon_N\ge3\Upsilon/4$ and $N\upsilon>-2\log\alpha$ hold for all $N\ge N_0$. For $N\ge N_0$, on $\mathcal G_N$, $\Lambda\ge2N(3\upsilon/4-\upsilon/4)=N\upsilon>-2\log\alpha$, so $P(\Lambda\le\chi^2_{2,1-\alpha})\le C_1'e^{-C_2N}$. For $N<N_0$ the bound holds trivially after replacing $C_1'$ by $C_1=\max\{C_1',e^{C_2N_0}\}$, since the right-hand side is then at least one.

\section{Existence and consistency of the maximum likelihood estimators}\label{app:lemma}
The following lemma, used in the proof of Theorem \ref{thm:power}, establishes the existence and consistency of the maximum likelihood estimators.
\begin{lemma}\label{lem:mle}
\begin{enumerate}
\item[(i)]  Let $k^*>0$ and let $\bm{y}_1,\dots,\bm{y}_n$ be a random sample from $\ESAG(k^*\bm{\mu}^*,\bm{V}^*)$. As $n\to\infty$, with probability tending to one, \eqref{loglik} has a maximum over $\bm{\delta}\in\R^5$, and every maximizer satisfies
\begin{equation*}
(\hat k,\hat{\bm{\mu}},\hat {\bm{V}})\pto(k^*,\bm{\mu}^*,\bm{V}^*).
\end{equation*}
\item[(ii)] Let the two samples of Section~\ref{sec:lrt} be drawn from $\ESAG(k_j\bm{\mu}^*,\bm{V}_j)$, $j=1,2$, with a common mean direction $\bm{\mu}^*$, and let Assumption~\ref{ass} hold. With probability tending to one, $\ell_0$ attains its maximum over $\bm{\delta}\in\R^8$, and every maximizer satisfies $(\tilde{\bm{\mu}},\tilde k_1,\tilde {\bm{V}}_1,\tilde k_2,\tilde {\bm{V}}_2)\pto(\bm{\mu}^*,k_1,\bm{V}_1,k_2,\bm{V}_2)$.
\end{enumerate}
\end{lemma}
\begin{proof}[Proof of Lemma~\ref{lem:mle}]
The proof is given in Steps A--E. We first establish the identifiability of $(k,\bm{\mu},\bm{V})$.
\paragraph{Step A.}
For $k>0$, $f(\bm{y})/f(-\bm{y})=M_2(w)/M_2(-w)$, whose logarithm has derivative
\[
\frac{M_2'(w)}{M_2(w)}+\frac{M_2'(-w)}{M_2(-w)}=h(w)+h(-w)>0
\]
with respect to $w$, because $M_2'(w)=2\int_{-\infty}^w\Phi(r)\,dr>0$. Hence $f$ determines $w(\bm{y})$ for every $\bm{y}$ and then, by \eqref{eq:dens}, $\frac{k^2}{2}+\frac32\log q(\bm{y})$. It therefore determines the quadratic form $\bm{y}\T(e^{k^2/3}\bm{V}^{-1})\bm{y}$ on $\mathbb S^2$, that is, the matrix $e^{k^2/3}\bm{V}^{-1}$, whose determinant is $e^{k^2}$. This gives $k$ and $\bm{V}$, and finally $w\sqrt q=k\,\bm{y}\T\bm{\mu}$ gives $\bm{\mu}$. For $\bm{m}=\bm{0}$, \eqref{eq:dens} is the angular central Gaussian density $q^{-3/2}/(4\pi)$. It satisfies $f(\bm{y})=f(-\bm{y})$ and therefore differs from every ESAG density with $k>0$.

Next, we establish an upper bound for the log-density at a single observation, which is valid for all parameter values.
\paragraph{Step B.}
Let $x_{0+}=\max(x_0,0)$. For every $\bm{y}\in \mathbb S^2$ and all parameter values,
\begin{equation}\label{eq:L1}
\log f(\bm{y};k\bm{\mu},\bm{V})\le-\log\pi+\log(1+k^2)-\frac{k^2}{2}\Big(1-\frac{x_{0+}^2}{q}\Big)-\frac32\log q .
\end{equation}
Indeed, if $w\le0$, then
\[
e^{w^2/2}M_2(w)=(2\pi)^{-1/2}\int_0^\infty r^2\exp(-r^2/2+rw)\,dr\le\tfrac12 .
\]
If $w>0$, then $M_2(w)\le1+w^2+w\phi(w)\le2(1+w^2)$, $w^2\le k^2$, and $k^2-w^2=k^2(1-x_0^2/q)$. By \eqref{eq:dens}, both cases give \eqref{eq:L1}.

The next step is to establish an upper bound for the average log--likelihood that holds simultaneously for all parameter values, with probability tending to one.
\paragraph{Step C.}
Let $f^*$ be the true density, $b^*=\sup_{\mathbb S^2}f^*<\infty$, $\varepsilon=\min\{1,(48\pi b^*)^{-1}\}$, and let $\mathcal V\subset \mathbb S^2$ be a finite set such that every point of $\mathbb S^2$ is within distance $\varepsilon/2$ of $\mathcal V$. Let $\mathcal A_n$ be the event that, for every $\bm{v}\in\mathcal V$, at most $n/4$ of the $\bm{y}_i$ satisfy $|\bm{v}\T \bm{y}_i|<3\varepsilon/2$. The band $\{\bm{y}\in \mathbb S^2:|\bm{v}\T \bm{y}|<3\varepsilon/2\}$ has area $6\pi\varepsilon$, so each of these proportions has mean at most $6\pi\varepsilon b^*\le1/8$, and Hoeffding's inequality \citep{hoeffding1963} gives $P(\mathcal A_n^c)\le|\mathcal V|e^{-n/32}$. Since $|\bm{v}'^\top \bm{y}|\le|\bm{v}\T \bm{y}|+\|\bm{v}-\bm{v}'\|$, on $\mathcal A_n$ at most $n/4$ of the $\bm{y}_i$ satisfy $|\bm{v}\T \bm{y}_i|<\varepsilon$, for every $\bm{v}\in \mathbb S^2$.

Fix a parameter value and let $x_{1i}=\bm{v}_1\T \bm{y}_i$ (if $\rho=1$, $\bm{v}_1$ is any unit vector orthogonal to $\bm{\mu}$). Then $q_i\ge x_{1i}^2/\rho$ and $q_i\ge\rho$. Let $\mathcal H=\{i:|x_{1i}|\ge\varepsilon\}$; on $\mathcal A_n$, $|\mathcal H|\ge3n/4$. For $i\in\mathcal H$, $-\frac32\log q_i\le\frac32\log\rho+3\log(1/\varepsilon)$ and $1-x_{0i+}^2/q_i\ge\varepsilon^2/2$; the latter is trivial if $x_{0i}\le0$, and otherwise follows from $q_i-x_{0i}^2\ge x_{1i}^2/\rho\ge\varepsilon^2$ and $1-x_{0i}^2/q_i\ge(q_i-x_{0i}^2)/(1+q_i-x_{0i}^2)$. For $i\notin\mathcal H$, $-\frac32\log q_i\le-\frac32\log\rho$. Averaging \eqref{eq:L1} over $i$ and using $\log\rho\le0$, we obtain on $\mathcal A_n$, for all parameter values simultaneously,
\begin{equation}\label{eq:L2}
\frac1n\sum_{i=1}^n\log f(\bm{y}_i;k\bm{\mu},\bm{V})\le U(k,\rho):=-\log\pi+3\log\frac1\varepsilon+\log(1+k^2)-\frac{3\varepsilon^2}{16}k^2+\frac34\log\rho .
\end{equation}
The function $U$ is bounded above and tends to $-\infty$ as $k\to\infty$, uniformly in $\rho$, and as $\rho\to0$, uniformly in $k$.

We can now prove part (i) of the lemma.
\paragraph{Step D.}
Let $\bar\ell^*=E\log f^*(\bm{y}_1)$, which is finite because $\log f^*$ is bounded, let $\ell^*$ be the log--likelihood at the true value, and let $\rho^*$ be the value of $\rho$ for $\bm{V}^*$. Choose $\bar k\ge k^*$ and $\underline\rho\le\rho^*$ such that $U(k,\rho)\le\bar\ell^*-2$ whenever $k>\bar k$ or $\rho<\underline\rho$. By Step C and the law of large numbers, the event $\mathcal A_n\cap\{n^{-1}\ell^*\ge\bar\ell^*-1\}$ has probability tending to one, and on it every parameter value with $k>\bar k$ or $\rho<\underline\rho$ has a log--likelihood smaller than $\ell^*$. The maximization over $\bm{\delta}\in\R^5$ can therefore be restricted to the set of $(\bm{m},\bm{V}^{-1})$ with $\bm{m}=k\bm{\mu}$, $0<k\le\bar k$ and $\rho\ge\underline\rho$. Let $\cP$ be the closure of this set in $\R^3\times\R^{3\times3}$; it is compact, and it adds only points with $\bm{m}=\bm{0}$. On $\mathbb S^2\times\cP$, $\log f(\bm{y};\bm{m},\bm{V})$ is continuous and bounded, because $q\in[\underline\rho,1/\underline\rho]$ and $|w|\le\bar k$. Hence $n^{-1}\ell\to E\log f(\bm{y}_1;\cdot)$ uniformly on $\cP$ almost surely \citep[Example~19.8]{vandervaart1998}, the maximum over $\cP$ is attained, and, by Step A and the Kullback--Leibler inequality, the limit is uniquely maximized at the true value. By \citet[Theorem~5.7]{vandervaart1998}, every maximizer over $\cP$ converges in probability to $(k^*\bm{\mu}^*,\bm{V}^{*-1})$. Since $k^*>0$, with probability tending to one these maximizers have $\bm{m}\neq\bm{0}$ and are therefore exactly the maximizers over $\bm{\delta}\in\R^5$. Part (i) now follows from $\hat k=\|\hat{\bm{m}}\|$ and $\hat{\bm{\mu}}=\hat{\bm{m}}/\hat k$. It remains to prove part (ii) of the lemma; this is accomplished in the next step.
\paragraph{Step E.}
Apply Step C to each sample, with constants $\varepsilon_j$, nets $\mathcal V_j$, events $\mathcal A^{(j)}_{n_j}$ and functions $U_j$. Let $f_j^*$ be the true density of sample $j$, $\bar\ell_j^*=E\log f_j^*(\bm{y}_{j1})$ and $r_j=n_j/N$. By Assumption~\ref{ass}, $r_j\ge\tau_j/2$ for large $N$. By the properties of $U_j$ in Step C, there are thus $\bar k\ge\max_jk_j$ and $\underline\rho\le\min_j\rho_j$ such that, for all large $N$,
\begin{equation}\label{eq:L3}
\sum_{j=1}^2r_jU_j(k_j',\rho_j')\le\sum_{j=1}^2r_j\bar\ell_j^*-2 \text{ whenever } k_j'>\bar k\text{ or }\rho_j'<\underline\rho\text{ for some }j,
\end{equation}
where $k_j'>0$ and $\rho_j'\in(0,1]$ denote arbitrary parameter values. Since $N^{-1}\ell_0$ at the true value exceeds $\sum_jr_j\bar\ell_j^*-1$ with probability tending to one, it follows from \eqref{eq:L2} and \eqref{eq:L3} that, with probability tending to one, the maximization of $\ell_0$ over $\bm{\delta}\in\R^8$ can be restricted to parameter values with $k_j'\le\bar k$ and $\rho_j'\ge\underline\rho$, $j=1,2$. The argument of Step D then applies to $N^{-1}\ell_0=\sum_jr_jn_j^{-1}\ell_j$ on the closure of this restricted set. Its uniform limit, the sum over $j$ of $\tau_j$ times the expected log-density of sample $j$, is uniquely maximized at the true value, by Step A and because $\tau_1,\tau_2>0$.
\end{proof}

\bibliography{biblio}
\bibliographystyle{chicago}   

\end{document}